\documentclass[a4paper,11pt]{article}
\usepackage{jcappub} 
\usepackage{lineno}
\usepackage[dvipsnames]{xcolor}
\usepackage{xfrac}
\usepackage[T1]{fontenc} 
\usepackage{aas_macros}
\usepackage{natbib}
\usepackage{tabularx}
\usepackage{bm}
\usepackage{hyperref}
\usepackage{subcaption}
\usepackage{mathrsfs}
\usepackage{soul}

\newcommand{\Msunh}{h^{-1}M_\odot}

\arxivnumber{1234.56789}
\title{Redshift dependence of baryonic feedback from kinematic Sunyaev-Zel'dovich profiles and X-ray gas fractions}

\author[a]{Aurel Schneider,}
\author[b]{Andrina Nicola,}
\author[c]{Jozef Bucko,}
\author[b]{Michael Kova\v{c},}
\author[d,e]{Robert Reischke,}
\author[f]{Sambit K. Giri,}
\author[g]{Kritti Sharma,}
\author[g,h]{Elisabeth Krause,}
\author[i,j]{Boryana Hadzhiyska,}
\author[l,m]{and Frank J. Qu}

\affiliation[a]{Department of Astrophysics, University of Zurich, Winterthurerstrasse 190, 8057 Zurich, Switzerland}
\affiliation[b]{Jodrell Bank Centre for Astrophysics, Department of Physics and Astronomy, The University of Manchester, Manchester M13 9PL, UK}
\affiliation[c]{Institute for Particle Physics and Astrophysics, ETH Zurich, Wolfgang Pauli Strasse 27, 8093 Zurich, Switzerland}
\affiliation[d]{Ruhr University Bochum, Faculty of Physics and Astronomy, Astronomical Institute (AIRUB), German Centre for Cosmological Lensing, 44780 Bochum, Germany}
\affiliation[e]{Argelander-Institut f\"ur Astronomie, Universit\"at Bonn, Auf dem H\"ugel 71, D-53121 Bonn, Germany}
\affiliation[f]{Department of Astronomy and Oskar Klein Centre, AlbaNova, Stockholm University, SE-10691 Stockholm, Sweden}
\affiliation[g]{Cahill Center for Astronomy and Astrophysics, MC 249-17 California Institute of Technology, Pasadena CA 91125, USA.}
\affiliation[h]{Department of Astronomy/Steward Observatory, University of Arizona, 933 North Cherry Avenue, Tucson, AZ 85721, USA}
\affiliation[i]{Department of Physics, University of Arizona, 1118 E Fourth Street, Tucson, AZ 85721, USA}
\affiliation[j]{Institute of Astronomy, Madingley Road, Cambridge, CB3 0HA, UK}
\affiliation[k]{Kavli Institute for Cosmology Cambridge, Madingley Road, Cambridge, CB3 0HA, UK}
\affiliation[l]{Kavli Institute for Particle Astrophysics and Cosmology, Stanford University, 452 Lomita Mall, Stanford, CA, 94305, USA}
\affiliation[m]{Department of Physics, Stanford University, 382 Via Pueblo Mall, Stanford, CA, 94305, USA}

\emailAdd{aurel.schneider@uzh.ch}

\abstract{
Baryonic feedback caused by energy injection from active galactic nuclei is a leading systematic for modern cosmological surveys. While the scale dependence of this effect has been investigated in numerous studies over the past few years, its redshift evolution remains largely unconstrained. In this study we investigate baryonic feedback between redshift 0.1 and 1 with two independent probes: (1) stacked kinematic Sunyaev-Zeldovich (kSZ) profiles from the Atacama Cosmology Telescope (ACT) and (2) X-ray gas fractions of groups and clusters observed with eROSITA and XMM-NEWTON. Both probes are modelled with our baryonification framework and validated against the FLAMINGO hydrodynamical simulations. For the kSZ profiles we develop a new forward model of the galaxy-halo connection, which treats central and satellite galaxies and their stellar masses self-consistently. Applying our model to observations, we find that the kSZ and X-ray results are consistent with each other and both point towards significant baryonic feedback. In terms of the matter power spectrum, we infer a gradual suppression surpassing one per cent at $k\gtrsim 0.3$ $h$/Mpc and reaching $\sim 20$ per cent at $k\sim 5$ $h$/Mpc. Regarding the redshift evolution, both probes show a feedback suppression of the power spectrum that becomes stronger from $z\simeq0.1$ to $z\simeq1$. This is in contrast to hydrodynamical simulations in which feedback effects tend to weaken towards higher redshifts.}

\begin{document}
\maketitle

\section{Introduction}\label{sec:intro}
Weak gravitational lensing and galaxy clustering are powerful cosmological probes of the late-time Universe. Past surveys such as KiDS, DES and HSC have measured the amplitude of matter fluctuations to a few per cent \citep{Wright:2025xka,2021A&A...646A.140H,2026arXiv260114559D,DES:2021vln,Li:2023tui,Dalal:2023olq} while the incoming Stage-IV surveys of \emph{Euclid} \citep{Euclid:2024yrr}, the Vera C.~Rubin Observatory's Legacy Survey of Space and Time (LSST) \citep{LSST:2008ijt} and the Nancy Grace Roman Space Telescope \citep{Spergel:2015sza} aim for sub-per cent precision on cosmological parameters. To achieve this level of precision, the matter power spectrum has to be predicted to about one per cent down to scales of $k\sim10\,h\,{\rm Mpc}^{-1}$, a regime where baryons can no longer be ignored \cite{Chisari:2019tus}. Feedback effects from active galactic nuclei (AGN) heat the gas in galaxy groups and clusters, pushing it beyond the virial radius. This redistribution of gas may cause a suppression of the matter power spectrum of order 10 per cent at $k\sim 0.5$--$10\,h\,{\rm Mpc}^{-1}$ \citep{vanDaalen:2011xb,Schneider:2015wta,Chisari:2019tus}. If ignored or mismodelled, the suppression can strongly bias the inferred cosmological parameters \citep{Semboloni:2011fe,Schneider:2019snl}. Modelling the effect with free parameters may significantly reduce the constraining power of the survey unless the parameters are informed by external data \citep{Schneider:2019xpf, Schneider:2021wds}.

Different hydrodynamical simulations do not exhibit the same strength of baryonic feedback. This is not surprising given that feedback processes are implemented through sub-grid models that have to be calibrated on observables \citep{vanDaalen:2019pst,Chisari:2019tus}. It is therefore important to constrain baryonic feedback with observations of gas around haloes. Particularly interesting probes are X-ray measurements around groups and clusters \citep{Grandis:2023qwx,Popesso:2024ref,Siegel:2025frt,Eckert:2025pcf,Bucko:2026eno},  thermal and kinematic Sunyaev-Zeldovich observations  \citep{AtacamaCosmologyTelescope:2020wtv,Amodeo:2020mmu,Troster:2021gsz,DES:2021sgf,Schneider:2021wds,McCarthy:2024tvp,DES:2024iny,Hadzhiyska:2024qsl,RiedGuachalla:2025byu,DarkEnergySurvey:2025btd,Kovac:2025aaa}, or the dispersion measures of fast radio bursts (FRBs) \citep{Reischke:2025srr,Sharma:2025lgt,Medlock:2025utc}. Next to these observables that are directly related to the gas distribution in the universe, weak lensing observations have recently become accurate enough to constrain the power suppression from feedback on their own, see e.g. Refs~\citep{DES:2020rmk,Schneider:2021wds,Amon:2022azi, DES:2022eua, Arico:2023ocu,Xu:2023qmp, Garcia-Garcia:2024gzy,2025A&A...703L...3B}.

As a result of the numerous studies mentioned above, a consistent picture of baryonic feedback suppression has emerged over the past decade. Energy injection from AGN pushes most of the gas out of galaxy groups into the intergalactic medium, while the most massive clusters retain most of their gas in their deep potential wells. As a result, the total matter power spectrum is suppressed compared to the gravity-only prediction above $k\sim0.2$--$0.5\,h\,{\rm Mpc}^{-1}$. The suppression increases towards smaller scales and reaches a maximum of about 10--30 per cent at $k\sim10\,h\,{\rm Mpc}^{-1}$, beyond which the stars in the centres of haloes increase the power again.

While the scale dependence of baryonic feedback has been well explored over the last decade, much less is known about its redshift dependence. X-ray observations typically probe low redshifts and kSZ stacks have so far mostly been carried out on single galaxy samples, at around $z\sim 0.5$ \citep{AtacamaCosmologyTelescope:2020wtv,Amodeo:2020mmu,McCarthy:2024tvp} but see also~\citep{Hadzhiyska:2024qsl}. Models of the baryonic suppression used for weak lensing studies therefore either assume baryonic parameters that stay constant over redshift or inherit the redshift evolution of the hydrodynamical simulations they were calibrated on \citep{Mead:2015yca,Mead:2020vgs,Arico:2020lhq,giri2021emulation,Salcido:2023etz,Schaller:2024jiq}. In simulations, the baryonic suppression of the power spectrum tends to remain constant until $z\sim 0.5$ before it starts to weaken towards $z\sim 1$ \citep{vanDaalen:2011xb,Springel:2017tpz,Chisari:2018prw,vanDaalen:2019pst,Schaller:2024jiq}. However, this evolution depends on the feedback implementation and has hardly been tested against observations. Furthermore, hydrodynamical simulations are typically calibrated at redshift zero \citep[e.g.][]{McCarthy:2016mry,Springel:2017tpz,Kugel:2023wte}, which means that results from higher redshift remain much more uncertain.

Quantifying the redshift evolution of baryonic feedback is important for upcoming cosmological analyses. Stage-IV weak lensing surveys will eventually reach source redshifts of $z\sim2-3$, with most of the lensing signal coming from structures at $z\sim0.3$-1. A wrong redshift dependence of the feedback model may propagate into the inferred cosmology, in particular into parameters that are sensitive to the growth history, such as those of dynamical dark energy.

In this paper we investigate the redshift dependence of baryonic feedback between $z\sim 0.1$ and 1 with two independent probes. First, we use the kSZ profiles measured by stacking the maps of the Atacama Cosmology Telescope (ACT) DR6 \citep{AtacamaCosmologyTelescope:2025vnj} around galaxies of the Dark Energy Spectroscopic Instrument (DESI) \citep{DESI:2022xcl} DR2 \citep{DESI:2025zgx}. We thereby focus on the bright galaxy sample (BGS) \citep{Hahn:2022dnf} at $z\simeq0.26$ and the luminous red galaxies (LRG) \citep{DESI:2022gle} in four redshift bins between $z\simeq0.5$ and 1.1 \citep{Qu:2026zyh,Hadzhiyska:2026uyq}. Second, we use the X-ray gas fractions of groups and clusters from the eROSITA Final Equatorial-Depth Survey \citep[eFEDS,][]{Liu:2021ewv} and the Cluster Heritage project with XMM-Newton \citep[CHEX-MATE,][]{CHEX-MATE:2020bie}, which we split into four redshift bins between $z\simeq0.14$ and 0.70 \citep{Bucko:2026eno}. Both are modelled with the baryonification model \citep{Schneider:2025zca}, which gives a consistent prediction of the gas profiles, the gas fractions and, through the emulator \textsc{BCemu} \citep{giri2021emulation}, the suppression of the matter power spectrum.

The kSZ signal is stacked around galaxies, but it is set by the gas in their host haloes. Its interpretation therefore depends on the galaxy-halo connection, which can be obtained either from galaxy-galaxy lensing of the stacked galaxies \citep{Siegel:2025frt,Liu:2026bsb} or statistically, from a halo occupation distribution (HOD) model. It is furthermore important to model the gas not only around central galaxies but also around satellites, which are offset from the centres of their host haloes and live in haloes of different mass \citep{McCarthy:2024tvp,Ondaro-Mallea:2026kqb}.

In this paper, we develop a forward model for the kSZ signal that combines the HOD with conditional stellar mass functions and a stellar selection function. It treats central and satellite galaxies and their stellar masses self-consistently, allowing us to use the stellar-mass distribution of the stacked galaxies as an additional constraint on the galaxy-halo connection and the stellar component of the baryonification model. The HOD itself is taken from external clustering and lensing analyses of the same galaxy samples. These samples differ in mean redshift, allowing us to study the redshift evolution of baryonic feedback.

For the X-ray analysis we follow the modelling approach presented in \citep{Bucko:2026eno}. However, we bin the data in redshift in order to investigate the specific redshift evolution for the X-ray probe as well.

The paper is structured as follows. The modelling pipelines are discussed in Sec.~\ref{sec:model} and validated against FLAMINGO simulations in Sec.~\ref{sec:flamingo}. In Sec.~\ref{sec:results_ksz} and \ref{sec:results_xray}, we present results based on observations of the kSZ profiles and X-ray gas fractions. In Sec.~\ref{sec:results_z} we take a closer look at the redshift evolution of baryonic feedback before concluding in Sec.~\ref{sec:conclusions}. Appendix~\ref{app:freeHOD} presents an alternative kSZ analysis with free HOD parameters and Appendix~\ref{app:parameter_zevol} investigates the redshift dependence of the individual model parameters.

\section{Modelling}\label{sec:model}
In this section we discuss our forward model for the kSZ profiles and the X-ray gas fractions. The former is based on gas profiles combined with a galaxy mass histogram and a prescription for the HOD. The latter is given by the gas and the total mass at $r_{500c}$, the radius corresponding to 500 times the critical density of the Universe. We use the baryonification framework to model the gas density profiles and fractions. The galaxy halo connection is obtained by combining the HOD with the galaxy mass histogram and conditional stellar mass functions for central and satellite galaxies.

\subsection{Profiles from baryonification}\label{sec:bfc}
The dark matter, stars and gas around haloes are modelled with analytical profiles from the baryonification (bfc) framework
\citep{Schneider:2015wta,Schneider:2018pfw,Schneider:2025zca}. Here we provide a summary of the most important terms, referring to Ref.~\citep{Schneider:2025zca} for a more detailed description.

The bfc model is based on the premise that a halo of mass $M_{\rm h}$ consists of dark matter (dm), inner gas (iga) and hot outer gas (hga), one central galaxy (cga) and a number of satellite galaxies (sga). The total density profile is given by
\begin{equation}
\rho_{\rm tot}(r)=(f_{\rm dm}+f_{\rm sga})\,\rho_{\rm dm}(r)+f_{\rm cga}\,\rho_{\rm cga}(r)
+f_{\rm hga}\,\rho_{\rm hga}(r)+f_{\rm iga}\,\rho_{\rm iga}(r),
\label{eq:rho_tot}
\end{equation}
where $f_i$ and $\rho_i$ (with $i=$ dm, iga, hga, cga, sga) denote fractions and normalised profiles of the different species. Neighbouring haloes add the
two-halo term
\begin{equation}
\rho_{\rm 2h}(r)=\left(1-e^{-k_{\rm ex}r/r_{200}}\right)\big[b(M_{\rm h})\,\xi_{\rm lin}(r)+1\big]\,\Omega_m\rho_{\rm crit},
\label{eq:rho_2h}
\end{equation}
with the linear halo bias $b(M_{\rm h})$, the linear matter correlation function $\xi_{\rm lin}(r)$ and $k_{\rm ex}=0.4$. See Refs.~\cite{Schneider:2025zca,Kovac:2025aaa} for more information about the modelling of the two-halo term.

The kSZ profiles and X-ray gas fractions predominantly rely on the hot gas profile which is given by
\begin{equation}
\rho_{\rm hga}(r|M_{\rm h})\propto \frac{1}{\left[1+r/r_{\rm c}\right]^{\beta(M_{\rm h})}
\left[1+(r/r_{\rm t})^{\gamma}\right]^{\delta/\gamma}},\qquad
\beta(M_{\rm h})=\frac{3\,(M_{\rm h}/M_c)^{\mu}}{1+(M_{\rm h}/M_c)^{\mu}},
\label{eq:rho_hga}
\end{equation}
where $\gamma=1.5$, $r_{\rm c}=\theta_{\rm c}r_{200}$ with $\theta_{\rm c}=0.15$. The truncation radius $r_{\rm t}$ is modelled according to the halo peak height. See Ref.~\citep{Schneider:2025zca} for more information. 

The dm and satellite profiles are described by a truncated NFW profile \citep{Baltz:2007vq, Oguri:2011vj} which is further altered by an adiabatic contraction and expansion effect caused by the central galaxy and the gas component. The central galaxy and inner gas profiles are modelled by exponentially truncated power laws. All parameters of the shapes of the dm, stellar and inner gas profiles are kept fixed.

The fractions of stars of both the central galaxy and the combined central plus satellite
galaxies are described by the Moster-type \citep{Moster:2012aaa} relations
\begin{equation}
f_{\rm cga}(M_{\rm h})=\frac{N_{\rm star}}{x^{-\zeta}+x^{\eta_{\rm tot}}},\qquad
f_{\rm star}(M_{\rm h})=\frac{N_{\rm star}}{x^{-\zeta}+x^{\eta_{\rm tot}-\delta\eta}},\qquad
f_{\rm sga}(M_{\rm h})=f_{\rm star}-f_{\rm cga},
\label{eq:fstar}
\end{equation}
with $x=M_{\rm h}/M_{\rm star}$. Here $N_{\rm star}$ is the normalisation, $M_{\rm star}$ the characteristic mass of the break, which we fix to $M_{\rm star}=2.5\times10^{11}\,\Msunh$ for all our samples (see Sect.~\ref{sec:data_ksz}), and $\zeta=1.376$ the low-mass slope \cite{Moster:2012aaa}. For simplicity, we fix $\delta\eta=\eta_{\rm tot}/2.5$ above the break (and $\delta\eta=0$ below), which provides a good match to hydrodynamical simulations. $\delta\eta$ only has a small effect on our analysis.

In summary, the bfc model used for the kSZ analysis contains three gas parameters ($M_c$, $\mu$, $\delta$) and two stellar
parameters ($N_{\rm star}$, $\eta_{\rm tot}$). For the X-ray analysis we vary the same three gas parameters but only one stellar parameter ($N_{\rm star}$) as the stellar-to-halo relation remains unconstrained.

\subsection{The galaxy-halo connection}\label{sec:galaxy_halo}
The mean numbers of central and satellite galaxies
as a function of halo mass can be described by the  standard halo occupation distribution (HOD) model \citep{Zheng:2004id},
\begin{eqnarray}
\langle N_{\rm cen}(M_{\rm h})\rangle &=& \frac{1}{2}\left[1+{\rm erf}\left(\frac{\log M_{\rm h}
-\log M_{\rm min}}{\sqrt{2}\,\sigma_{\log M}}\right)\right],\label{eq:Ncen}\\
\langle N_{\rm sat}(M_{\rm h})\rangle &=& \left(\frac{M_{\rm h}-\kappa M_{\rm min}}{M_1}\right)^{\alpha}
\Theta_{\rm H}\!\left(M_{\rm h}-\kappa M_{\rm min}\right),\label{eq:Nsat}
\end{eqnarray}
where $M_{\rm min}$ is the halo mass at which half of the haloes host a central of the
sample, $\sigma_{\log M}$ the width of that transition, $\kappa M_{\rm min}$ the halo mass
below which there are no satellites, $M_1$ the mass at which a halo hosts on average one
satellite, and $\Theta_{\rm H}$ the Heaviside step function.

Combining the HOD equations with the  halo mass
function $n_{\rm h}(M_{\rm h})\equiv \mathrm{d}n/\mathrm{d}\ln M_{\rm h}$ gives the sample's galaxy number density, satellite fraction and mean halo mass
\begin{align}
n_{\rm gal}&=\int \mathrm{d}\ln M_{\rm h}\,n_{\rm h}\big(\langle N_{\rm cen}\rangle+\langle N_{\rm sat}\rangle\big),\qquad
f_{\rm sat}=\frac{1}{n_{\rm gal}}\int \mathrm{d}\ln M_{\rm h}\,n_{\rm h}\langle N_{\rm sat}\rangle,\nonumber\\
\langle M_{\rm h}\rangle&=\frac{1}{n_{\rm gal}}\int \mathrm{d}\ln M_{\rm h}\,n_{\rm h}\,M_{\rm h}\big(\langle N_{\rm cen}\rangle+\langle N_{\rm sat}\rangle\big).
\label{eq:hod_moments}
\end{align}
The galaxy-weighted mean halo mass $\langle M_{\rm h}\rangle$ includes the haloes of the central galaxy as well as the host halo of the satellites. For the halo mass function we use the Sheth--Tormen form \citep{Sheth:1999mn}
with $q=0.8433$ and $p=0.3642$, fitted to the $M_{\rm 200c}$ mass function of FLAMINGO at
$z=0.55$. We have checked that using a Tinker halo mass function \cite{Tinker:2008ff}  instead has a negligible impact on the results. 

The HOD formalism gives us the number of galaxies as a function of halo mass, without specifying their stellar masses. We use conditional stellar mass functions to model the stellar mass of
\emph{all} galaxies within one halo. The central galaxies are assumed to follow a log-normal distribution
\begin{equation}
p_{\rm cen}(M_*|M_{\rm h})=\frac{1}{\sqrt{2\pi}\,\sigma_{\ln M_*}}
\exp\left[-\frac{\big(\ln M_*-\ln\bar M_*(M_{\rm h})\big)^2}{2\sigma_{\ln M_*}^2}\right],
\label{eq:pcen}
\end{equation}
where $\bar M_*(M_{\rm h})$ is the median stellar mass of the centrals at fixed halo mass and
$\sigma_{\ln M_*}=\ln 10\,\sigma_{\log M_*}$ their scatter. The satellite galaxies follow a modified Schechter function \citep{Yang:2008eg},
\begin{equation}
p_{\rm sat}(M_*|M_{\rm h})=\left(\frac{M_*}{M_{*,s}}\right)^{\alpha_s+1}
\exp\left[-\left(\frac{M_*}{M_{*,s}}\right)^{2}\right],\qquad
M_{*,s}(M_{\rm h})=f_{*,s}\,\bar M_*(M_{\rm h}),
\label{eq:psat}
\end{equation}
where we assume $\alpha_s=-1.2$ and $f_{*,s}=0.56$, in agreement with Ref.~\cite{Yang:2008eg}, who find best-fitting values of
$\alpha_s$ between $-1.1$ and $-1.6$, slightly steepening with halo mass. We checked that our results are not sensitive to the exact choice of $\alpha_s$ and $f_{*,s}$.  

A realistic galaxy sample is typically incomplete, i.e. it does not contain all galaxies of a given stellar mass. We assume a selection function following a Fermi-Dirac-like smooth step function
\begin{equation}
S(M_*)=\left[\exp\left(\frac{1-M_*/M_{\rm th}}{\ln 10\,\sigma_S}\right)+1\right]^{-1},
\label{eq:selection}
\end{equation}
where $\sigma_S$ is the width of the step at the threshold $M_{\rm th}$. The same selection function acts on the central and satellite galaxy sample. Where the sample is defined by a stellar-mass cut, the hard cut is applied on top of $S(M_{*})$.

The normalised conditional stellar mass
functions of the selected centrals and satellites of a halo are then given by
\begin{align}
\phi_{\rm cen,sat}(M_*|M_{\rm h})&=\frac{S(M_*)\,p_{\rm cen,sat}(M_*|M_{\rm h})}{Z_{\rm cen,sat}(M_{\rm h})},\nonumber\\
Z_{\rm cen,sat}(M_{\rm h})&=\int \mathrm{d}\ln M_*\;S(M_*)\,p_{\rm cen,sat}(M_*|M_{\rm h}).
\label{eq:phi_sel}
\end{align}
Combining the mean halo occupations with the conditional stellar mass functions, we obtain the number density of galaxies per stellar mass
\begin{equation}
\frac{dn}{d\ln M_*}=\int \mathrm{d}\ln M_{\rm h}\;n_{\rm h}(M_{\rm h})
\Big[\langle N_{\rm cen}(M_{\rm h})\rangle\,\phi_{\rm cen}(M_*|M_{\rm h})
+\langle N_{\rm sat}(M_{\rm h})\rangle\,\phi_{\rm sat}(M_*|M_{\rm h})\Big]
\end{equation}

With the formalism developed above, it is also possible to separate the galaxy sample into different stellar mass bins. The mean numbers of selected centrals and satellites within stellar masses in a given bin $j$ enclosed by the masses $[M_j^{\rm lo},M_j^{\rm hi}]$ are given by
\begin{align}
\langle N_{{\rm cen},j}(M_{\rm h})\rangle&=\langle N_{\rm cen}(M_{\rm h})\rangle
\int_{\ln M_j^{\rm lo}}^{\ln M_j^{\rm hi}}\phi_{\rm cen}(M_*|M_{\rm h})\,\mathrm{d}\ln M_*,\nonumber\\
\langle N_{{\rm sat},j}(M_{\rm h})\rangle&=\langle N_{\rm sat}(M_{\rm h})\rangle
\int_{\ln M_j^{\rm lo}}^{\ln M_j^{\rm hi}}\phi_{\rm sat}(M_*|M_{\rm h})\,\mathrm{d}\ln M_*.
\label{eq:Nj}
\end{align}
The total number density of selected galaxies in bin $j$ is finally given by
\begin{equation}
n_j=\int \mathrm{d}\ln M_{\rm h}\;n_{\rm h}(M_{\rm h})\big[\langle N_{{\rm cen},j}\rangle
+\langle N_{{\rm sat},j}\rangle\big].
\label{eq:nj}
\end{equation}
We do not use these bin-specific occupation numbers in this paper. However, we note that they can be used to separate a galaxy sample (with a given HOD parametrisation) into different mass bins to study, for example, the mass dependence of feedback.

\subsection{Stacked kSZ profiles}\label{sec:ksz}
Using the gas profiles and stellar information from the bfc model and the HOD, we now describe the modelling process of the stacked kSZ profiles.  We start by describing the optical depth
\begin{equation}
\tau(\theta|M_{\rm h})=2\sigma_T(1+z)^2\int_0^\infty \mathrm{d}l\;
n_e\!\left(\sqrt{l^2+\chi^2\theta^2}\,\middle|\,M_{\rm h}\right),\qquad
n_e(r)=\frac{1+X_{\rm H}}{2}\,\frac{\rho_{\rm gas}(r)}{m_{\rm amu}},
\label{eq:tau}
\end{equation}
where $\theta$ is the projected angle on the sky, $\chi$ is the comoving distance, $n_e$ the comoving electron density, $X_{\rm H}=0.76$
and the factor $(1+z)^2$ converts comoving to physical units \citep{Amodeo:2020mmu}. We assume both the hot and the inner gas to be ionised, each with its share of the two-halo term,
\begin{equation}
\rho_{\rm gas}(r|M_{\rm h})=f_{\rm hga}\,\rho_{\rm hga}(r)+f_{\rm iga}\,\rho_{\rm iga}(r)
+\big(f_{\rm hga}+f_{\rm iga}\big)\,\rho_{\rm 2h}(r),
\label{eq:rho_gas}
\end{equation}
where we neglect neutral gas, which should not make up more than a few per cent of the total gas. The kSZ temperature is given by
\begin{equation}
\Delta T_{\rm kSZ}(\theta|M_{\rm h})=\frac{v_{\rm r}}{c}\,\tau(\theta|M_{\rm h})\,T_{\rm CMB}.
\label{eq:TkSZ}
\end{equation}
The linear line-of-sight bulk velocity $v_{\rm r}$ is slightly redshift dependent. Following Ref. \citep{Guachalla:2023lbx} it is given by
\begin{equation}
v_{\rm r} = \frac{H(z)f(z)D(z)}{(1+z)}\left[\frac{1}{6\pi^2}\int \mathrm{d}k P_{\rm lin}(k,z=0)\right]^{\frac{1}{2}}
\end{equation}
where $H(z)$ is the Hubble parameter, $D(z)$ the growth factor, and $f(z)=\mathrm{d}\ln D/\mathrm{d}\ln a$.

The stacking of galaxies is mimicked by summing over all haloes of different masses using weights from the halo mass function
\begin{equation}
\bar\tau(\theta)=\frac{\sum_iw_i\big[\langle N_{\rm cen}\rangle_i\,\tau(\theta|M_{{\rm h},i})
+\langle N_{\rm sat}\rangle_i\,\tau_{\rm sat}(\theta|M_{{\rm h},i})\big]}
{\sum_iw_i\big[\langle N_{\rm cen}\rangle_i+\langle N_{\rm sat}\rangle_i\big]},\qquad
w_i=\int_{{\rm bin}\,i}\mathrm{d}\ln M_{\rm h}\,n_{\rm h},
\label{eq:tau_stack}
\end{equation}
where $\langle N\rangle_i$ are the binned values from the HOD. We exclude the lowest-mass bins that together contain less than $10^{-3}$ of the galaxies.

While Eq.~\eqref{eq:tau} describes the optical depth around central galaxies, satellite galaxies are offset from the centre of their host halo, which needs to be taken into account. We model the profile at an offset $t$ via the convolution
\begin{equation}
\tau_{\rm sat}(\theta|M_{\rm h})=\frac{\displaystyle\int_0^{\theta_{200}}\mathrm{d}t\;t\,\Sigma_{\rm nfw}(t)\;
\frac{1}{\pi}\int_0^\pi \mathrm{d}\varphi\;
\tau\!\left(\sqrt{\theta^2+t^2-2\theta t\cos\varphi}\,\middle|\,M_{\rm h}\right)}
{\displaystyle\int_0^{\theta_{200}}\mathrm{d}t\;t\,\Sigma_{\rm nfw}(t)},
\label{eq:tau_sat}
\end{equation}
where $\Sigma_{\rm nfw}$ is the projected NFW profile \citep{Navarro:1995iw} with a scale radius $1.5\,r_{200}/c$, i.e. with satellites that are somewhat less concentrated than the dark matter profile \citep{Nagai:2004ac,Budzynski:2012yd}.

In the CMB data from the Atacama Cosmology Telescope (ACT), the stacked map ($\Delta T_{\rm kSZ}$) is convolved with the beam and filtered with the compensated aperture photometry (CAP) filter \citep{AtacamaCosmologyTelescope:2020wtv}, which subtracts the mean of a ring of equal area from the disk,
\begin{equation}
T_{\rm CAP}(\theta_d)=\int \mathrm{d}^2\theta\,W_{\theta_d}(\theta)
\int \mathrm{d}^2\theta'\,\Delta T_{\rm kSZ}(\theta')\,B\big(|\boldsymbol{\theta}-\boldsymbol{\theta}'|\big),
\label{eq:cap}
\end{equation}
with the filter function
\begin{equation}
W_{\theta_d}(\theta)=
\begin{cases}
1, & \theta<\theta_d,\\
-1, & \theta_d<\theta<\sqrt2\,\theta_d,\\
0, & \text{otherwise}.
\end{cases}
\end{equation}
For the DESI$\times$ACT stacks, $B$ is a Gaussian beam with ${\rm FWHM}=1.6'$. At small apertures, the measured signal depends on how the map is pixelised. We therefore apply the measurement pipeline of ThumbStack \citep{AtacamaCosmologyTelescope:2020wtv} to the model map. First, we convolve the model with the beam and sample it on the $0.5'$ pixels of the ACT map. We then interpolate this map bilinearly onto $0.25'$ cutouts centred on the galaxy. Finally, we average the result over the possible sub-pixel positions of the galaxy. The disk consists of the cutout pixels within $\theta_d$, the ring of those between $\theta_d$ and $\sqrt2\,\theta_d$. The ring is re-weighted so that it has the same number of pixels as the disk. We build the cutouts with the geometry of ThumbStack itself. Pixels lying exactly on an aperture edge are thus assigned to the disk or ring as in the measurement. For the FLAMINGO mock (Sec.~\ref{sec:flamingo}), we follow Ref.~\cite{McCarthy:2024tvp}: we use the measured ACT beam, the pixel window of the HEALPix maps ($N_{\rm side}=8192$) and the continuous aperture filter.

\subsection{X-ray and kSZ gas fractions}\label{sec:xray_model}
X-ray instruments measure radiation from hot ionised gas via thermal bremsstrahlung. We therefore define the hot gas fraction
\begin{equation}
f_{\rm hga,500c}=\frac{M_{\rm hga}(<r_{500c})}{M_{\rm tot}(<r_{500c})},
\label{eq:fgas500}
\end{equation}
where $M_{\rm hga}$ and $M_{\rm tot}$ are the integrated mass profiles of the hot gas and total matter components at $r_{500c}$. The hot gas fraction does not include the inner gas component which is supposed to be cold enough to not emit in X-rays. Note that later on in the paper we also define the total gas fraction 
\begin{equation}
f_{\rm gas,500}=\frac{M_{\rm gas}(<r_{500c})}{M_{\rm tot}(<r_{500c})},
\label{eq:fgas500B}
\end{equation}
with $M_{\rm gas}= M_{\rm hga}+M_{\rm iga}$. The total gas fraction is used in the context of kSZ that is sensitive to all ionised gas. Throughout the paper we assume neutral gas to be negligible which is a good assumption for galaxy groups and clusters \citep[see e.g.][]{Villaescusa-Navarro:2018vsg,Obuljen:2018kdy,Guo:2020stack}.

\subsection{Summarising the modelling pipelines}\label{sec:pipeline}
In this paper we run two main pipelines, one for stacked kSZ profiles and one for X-ray gas fractions. Table~\ref{tab:priors} provides an overview of the free parameters for both pipelines. The sampling procedure is performed with the importance nested sampling code \textsc{nautilus} \citep{Lange:2023ydq}.

\paragraph{kSZ pipeline.} In order to efficiently constrain baryonic feedback with kSZ profiles, one has to understand the galaxy-halo connection of the galaxy sample used for the stacking. The kSZ signal around a given tracer galaxy strongly depends on the mass of the corresponding host halo. Ideally, halo masses are cross-correlated to tracer galaxies, which can be obtained, for example, by combining galaxy and lensing data \citep{Siegel:2025frt,Liu:2026bsb}. If such a direct measurement is not available, it is possible to use galaxy clustering or weak lensing observations to constrain a HOD model, which gives the number of central and satellite galaxies as a function of halo mass.

The analysis carried out in this paper is based on the kSZ signal from ACT stacked around different samples of DESI galaxies. While the data will be presented in more detail later on (Sec.~\ref{sec:data_ksz}), we will now give an overview of the kSZ inference pipeline. For a given galaxy sample, we assume to know the stacked kSZ profile and the galaxy stellar mass histogram. Furthermore, we have HOD parameter values for each galaxy sample that have been constrained using external clustering or lensing data \citep[see][]{Qu:2026zyh,Hadzhiyska:2026uyq}.

We pursue two modelling options. In our baseline approach we take the external HOD measurement at face value and use the errors on the individual HOD parameters as priors. We assume independent Gaussian priors, which are symmetric where the published lower and upper errors agree (the LRG samples) and two-sided, i.e.\ with different widths below and above the median, where they differ (BGS-11). All priors are truncated at $5\sigma$ and at the physical bounds of the parameters. The HOD priors then fix the mean halo mass and the satellite fraction of each sample, while the stellar-mass histogram constrains how the stellar masses are distributed over the haloes.

In a second, more conservative approach (discussed in Appendix~\ref{app:freeHOD}) we assume to have no direct knowledge of the HOD parameter values, but instead, we have a measurement of the mean halo mass $\langle M_{\rm h}\rangle$ of the full sample. The mean halo mass can either be obtained directly via a weak-lensing cross-correlation analysis or indirectly from a measurement of the linear halo bias. The latter can be measured on large-scale data alone, providing a more conservative measurement than fitting an HOD model down to nonlinear scales. In our case we estimate the mean halo mass by integrating the halo mass function times the HOD central and satellite occupation over halo mass. In the inference analysis the mean halo mass is accounted for in the likelihood term together with the kSZ profile and the galaxy mass histogram, while HOD model parameters are kept free within uninformative, flat priors. Since the mean halo mass inferred from an HOD fit depends on the assumed mass function and halo-mass definition, we add a systematic error of 0.1~dex in quadrature to its measurement error. This error accounts for potential differences in the mass measurement as well as model assumptions such as the assumed halo mass function.

In both approaches a total of 14 parameters are varied during the inference process: three gas parameters ($\log M_c$, $\mu$, $\delta$) and two parameters of the stellar-to-halo mass relation ($N_{\rm star}$, $\eta_{\rm tot}$), four parameters of the galaxy sample ($\sigma_{\log M_*}$, $\log M_{\rm th}$, $\sigma_S$, $\log f_{\rm sys}$), and five HOD parameters ($\log M_{\rm min}$, $\sigma_{\log M}$, $\kappa$, $\log M_1$, $\alpha$).

\paragraph{X-ray pipeline.} The X-ray data used in this paper come from the eROSITA \citep{eROSITA:2020emt} and XMM-Newton \citep{XMM:2001haf} space telescopes. We use the gas fractions that Ref.~\cite{Bucko:2026eno} derived from stacked X-ray profiles (Sect.~\ref{sec:data_xray}). They depend on the de-projection of the profiles and on the calibration of the total masses and are therefore inherently model dependent.

Each data point is modelled using  Eq.~\eqref{eq:fgas500} at its individual redshift. This means that we vary the three gas parameters ($\log M_c$, $\mu$, $\delta$) during the inference process. Since we have no information about the stellar content, we also vary $\log N_{\rm star}$ within a broad flat prior of $\pm0.3$~dex (Sect.~\ref{sec:data_xray}), while keeping the other stellar parameters fixed. Note that the data do not constrain $N_{\rm star}$; its posterior follows the prior.

\begin{table}
\centering
\small
\begin{tabularx}{\textwidth}{lXcc}
\hline
parameter & meaning & DESI$\times$kSZ analysis & X-ray analysis\\
\hline
$\log M_c$ & characteristic mass of gas ejection [$\Msunh$] & $[11,\,15]$ & $[11,\,15]$\\
$\mu$ & width of the transition in $\beta(M_{\rm h})$ & $[0,\,2]$ & $[0,\,2]$\\
$\delta$ & outer slope of the gas profile & $[2,\,8]$ & $[2,\,8]$\\
$N_{\rm star}$ & normalisation of the SHMR & $[0.05,\,0.5]$ & $N_{\rm star}^{\rm DESI}\times10^{\pm0.3}$\\
$\eta_{\rm tot}$ & high-mass slope of the SHMR & $[0,\,1.5]$ & $\eta_{\rm tot}^{\rm DESI}$ (fixed)\\
\hline
$\sigma_{\log M_*}$ & scatter of central stellar mass & $[0.02,\,0.5]$ & n/a\\
$\log M_{\rm th}$ & selection threshold [$M_\odot$] & $[9.5,\,12]$ & n/a\\
$\sigma_S$ & width of the selection & $[0.02,\,0.6]$ & n/a\\
$\log f_{\rm sys}$ & fractional model error of the histogram & $[-3,\,-0.3]$ & n/a\\
\hline
$\log M_{\rm min}$ & central occupation [$\Msunh$] & Gaussian & n/a\\
$\sigma_{\log M}$ & width of the central occupation & Gaussian & n/a\\
$\kappa$ & satellite cut-off, $\kappa M_{\rm min}$ & Gaussian & n/a\\
$\log M_1$ & one satellite per halo [$\Msunh$] & Gaussian & n/a\\
$\alpha$ & slope of the satellite occupation & Gaussian & n/a\\
\hline
\end{tabularx}
\caption{\label{tab:priors}Parameters and prior ranges of the DESI$\times$kSZ and X-ray analysis pipelines. Intervals give the ranges of the flat priors, and n/a means that the parameter is not part of the model. $N_{\rm star}^{\rm DESI}$ and $\eta_{\rm tot}^{\rm DESI}$ are the median values from the DESI$\times$kSZ fit closest in redshift. The first block describes the bfc gas and stellar parameters, the second block the parameters associated with the galaxy sample and the selection function, and the third block the HOD parameters. In our baseline analysis, the HOD parameters have Gaussian priors centred on the published values of each tracer (two-sided for BGS-11, with different widths below and above the median). For the alternative approach presented in Appendix~\ref{app:freeHOD}, we use flat priors instead.}
\end{table}

\section{Validation with FLAMINGO}\label{sec:flamingo}
In this section we validate our pipeline against simulated mock data from the FLAMINGO suite \citep{Schaye:2023jqv,Kugel:2023wte}. We focus on the fiducial simulation (L1\_m9) as well as the model with the strongest AGN feedback, the fgas-8$\sigma$ run (L1\_m9\_fgas-8$\sigma$). 
The stacked kSZ profiles are taken from Ref.~\cite{McCarthy:2024tvp} and the galaxy histogram as well as the average number of central and satellite galaxies per halo are directly measured from the simulation snapshots at $z=0.55$. As the stellar mass of a galaxy, we take the mass of its stars within 50~kpc \cite{McCarthy:2024tvp}. Note that all galaxies above a stellar mass cut of $\log(M_*/M_{\odot})=11.2$ are included. This is in contrast to realistic galaxy samples, which become incomplete towards small stellar masses and have to be modelled using a selection function. For the kSZ analysis we test our baseline analysis here, assuming an external HOD with Gaussian priors on its parameters. An alternative approach with constraints on the mean halo mass instead of the HOD parameters is shown in Appendix~\ref{app:freeHOD_flamingo}.

\subsection{kSZ profiles}\label{sec:flamingo_ksz_fixedHOD}
\begin{figure}
\centering
\includegraphics[width=0.99\textwidth]{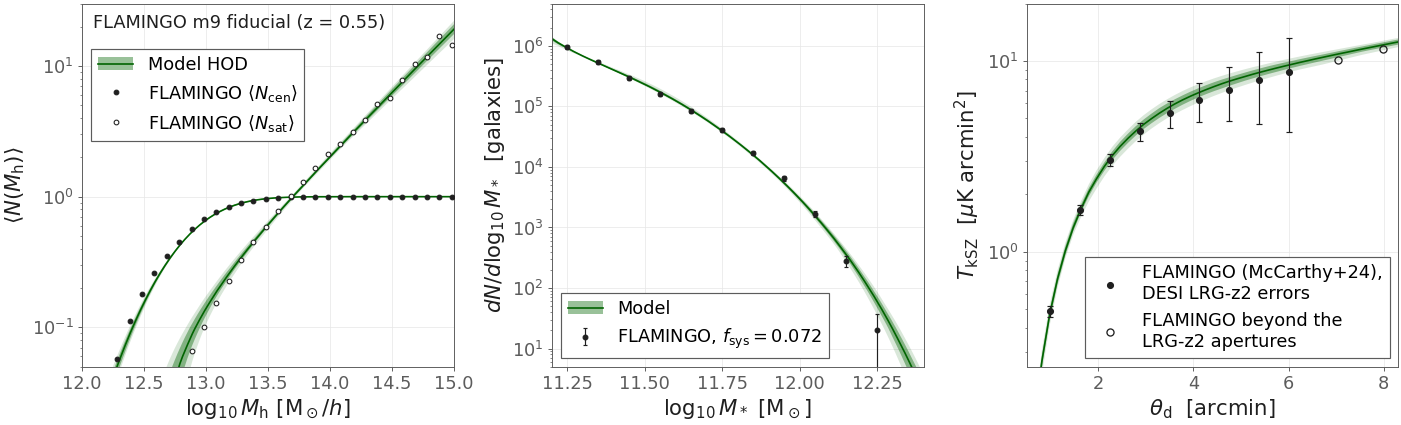}\\
\includegraphics[width=0.99\textwidth]{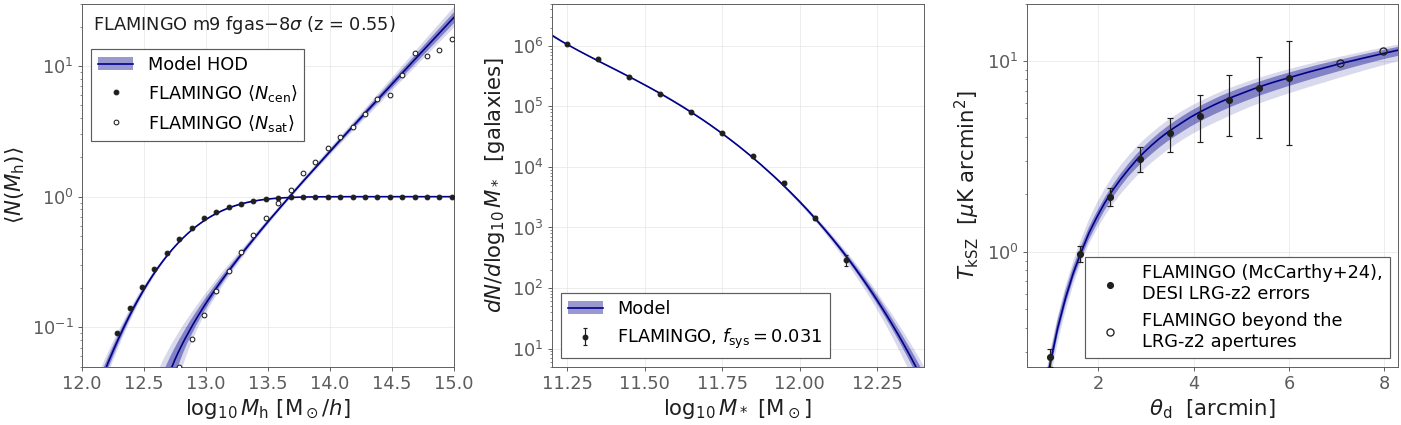}
\caption{\label{fig:fit-flamingo} Mean central and satellite galaxy numbers as a function of halo mass, stellar histogram, and stacked kSZ profile of the FLAMINGO fiducial (top) and FLAMINGO fgas-$8\sigma$ simulations (bottom). Black dots are direct measurements from the simulations. Our model is shown as coloured lines and bands.}
\end{figure}

We first test our baseline kSZ pipeline, which is based on the kSZ profile, the galaxy mass histogram, and the HOD of the sample. We first create a mock for the HOD by directly measuring the halo occupation numbers $\langle N_{\rm cen}\rangle$ and $\langle N_{\rm sat}\rangle$ in both Flamingo simulations. We then fit the standard HOD of Eqs.~\eqref{eq:Ncen} and \eqref{eq:Nsat} to these measurements and use its best-fitting parameters as the means of the Gaussian priors. As their widths, we take the errors of the published HOD from DESI LRG-z2  which is the most constraining HOD from the DESI sample (see Table~\ref{tab:samples}). The occupation numbers as a function of halo mass, as well as the HOD of the model, are shown in the left-most panels of Fig.~\ref{fig:fit-flamingo}. The model fits the measurements well for both the FLAMINGO fiducial (top) and the fgas-8$\sigma$ simulations (bottom). The priors leave the central occupation nearly fixed, while the satellite occupation keeps some freedom near its cut-off ($\kappa$) and in its slope ($\alpha$).

Next to the HOD, we also construct a mock data-set of the galaxy sample and the stacked kSZ profile. We measure the stellar-mass histogram directly in the simulations. Its fit includes the fractional model error $f_{\rm sys}$ as a free parameter (see Sec.~\ref{sec:pipeline}). We obtain the stacked kSZ profile from Ref.~\citep{McCarthy:2024tvp} for both the FLAMINGO fiducial and fgas-8$\sigma$ runs. We then construct the mock data set by placing data points on the FLAMINGO profiles at the apertures of the DESI LRG-z2 measurement ($\theta_{\rm d}=1$--$6'$), with the covariance matrix of the same sample (which has the msallest errors of all DESI samples on the kSZ profiles as well). 

Once the mock HOD, the galaxy mass histogram, and the kSZ profile are constructed, we run an inference analysis varying the parameters specified in Table~\ref{tab:priors}. All parameters have flat priors, except the HOD parameters, which have Gaussian priors corresponding to our mock. The resulting best fits as well as 68 and 95 per cent contours are shown as green and blue bands in Fig.~\ref{fig:fit-flamingo}. The halo occupation, stellar histogram, and stacked kSZ profiles are all well fitted by the model. In the case of FLAMINGO fiducial, a small shift is visible compared to the outer points of the kSZ profile. Note, however, that these data points are highly correlated, which can make visual inspection misleading. 

Once the model is constrained on the simulation data, we can use it to predict quantities such as the stellar-to-halo mass relation (SHMR), the gas fraction at $r_{500}$ and the suppression of the matter power spectrum. Since these quantities can also be measured directly in the simulation, we can validate our model.

\begin{figure}
\centering
\includegraphics[width=0.99\textwidth]{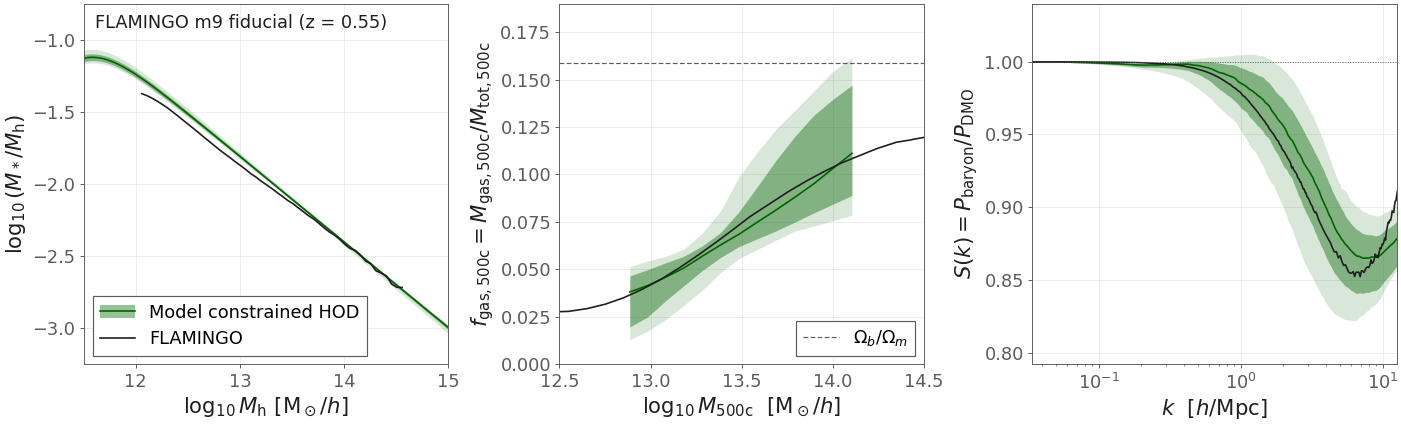}\\
\includegraphics[width=0.99\textwidth]{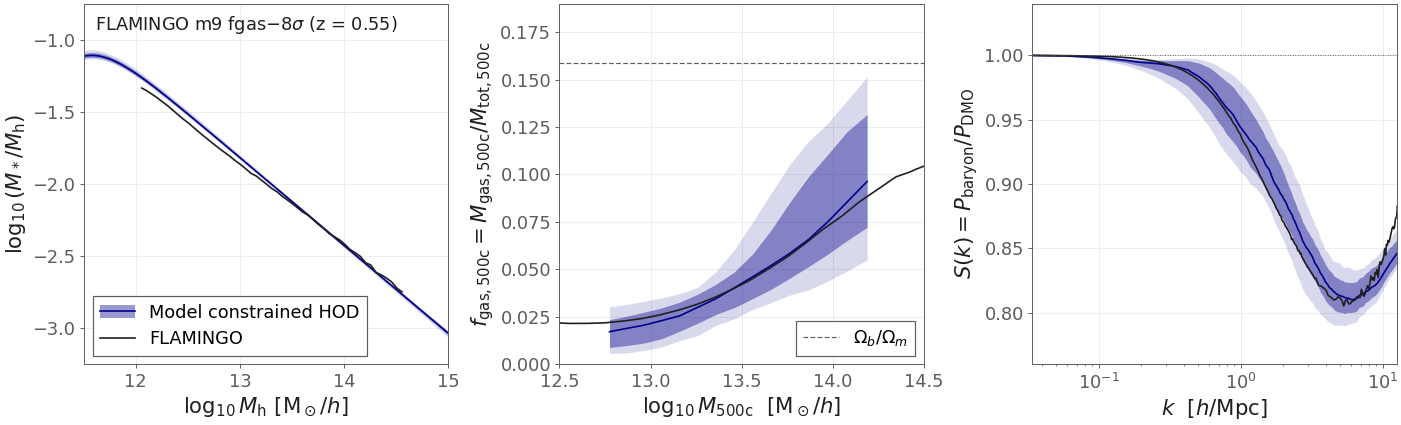}
\caption{\label{fig:result-HODfixed-flamingo} Stellar-to-halo-mass relation (left), gas fraction at $r_{500}$ (centre), and baryonic suppression of the matter power spectrum (right) for the FLAMINGO m9 fiducial (top) and m9 fgas-8$\sigma$ (bottom) simulations. The black lines correspond to the direct measurements from the simulations. The coloured band show the 68 and the 95 per cent contours from the model constrained on the stellar histogram and the stacked kSZ profile. The gas fractions are shown at halo masses that contribute 68 per cent of the total kSZ signal. Halo masses outside of this regime are not shown.}
\end{figure}

The resulting quantities are shown in Fig.~\ref{fig:result-HODfixed-flamingo} with direct simulation measurements in black and model predictions in colour. The left-hand panel illustrates the stellar-to-halo mass relation. The model provides a very good fit at large halo masses above $5\times10^{13}$ M$_{\odot}/h$; below this mass the model over-predicts the relation. Note that the stellar-to-halo mass relation is nearly exclusively constrained by the galaxy histogram and hardly affects the gas parameters. 

The central panel of Fig.~\ref{fig:result-HODfixed-flamingo} shows the gas fraction at $r_{500}$ as a function of halo mass. This quantity is predominantly constrained by the kSZ profile. We show the gas fraction over a mass range that corresponds to haloes contributing 68 per cent of the full kSZ signal\footnote{Note that many haloes of the stack have masses below this range, but they contribute little to the kSZ signal.}. Both the amplitude and slope of the predicted gas fraction agree very well with direct measurements from the simulation.

\begin{figure}
\centering
\includegraphics[width=0.99\textwidth]{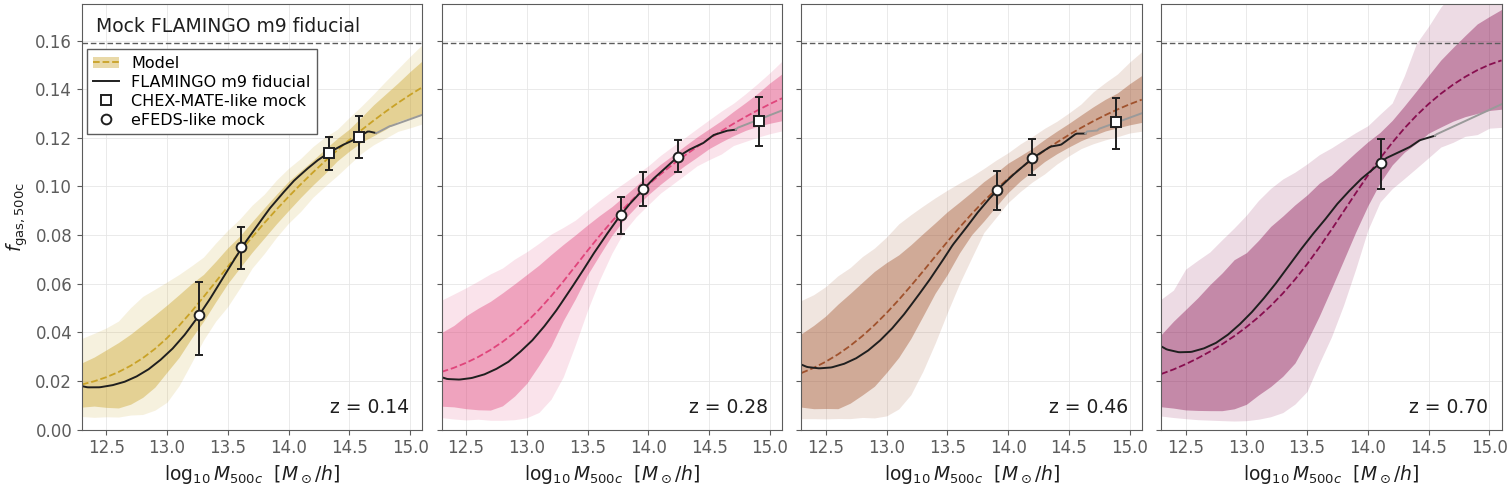}\\
\includegraphics[width=0.99\textwidth]{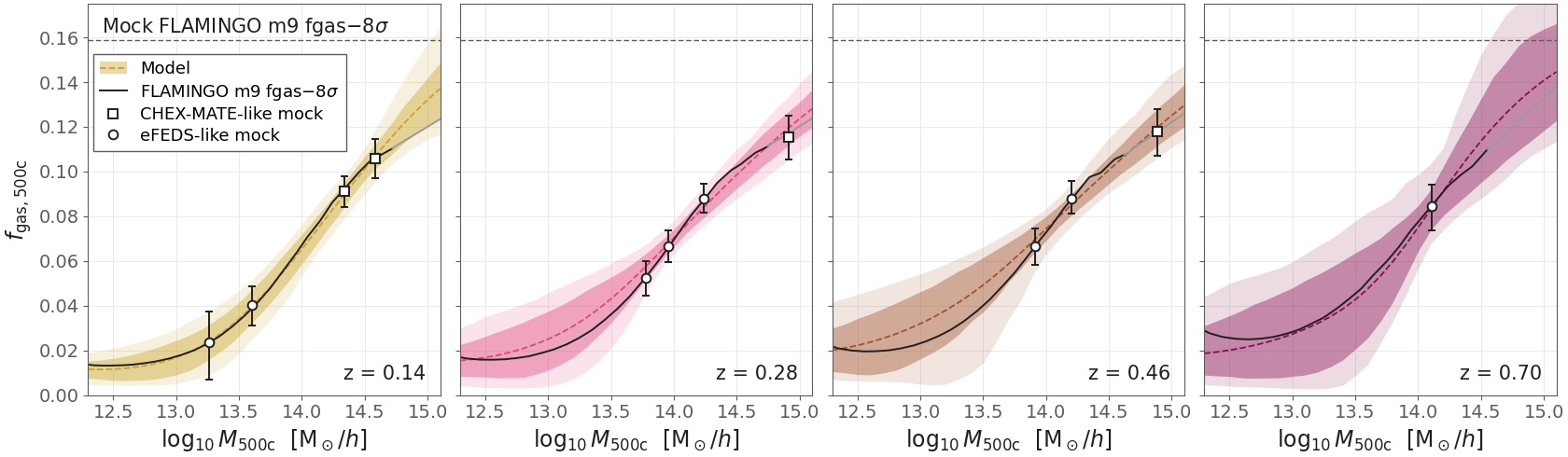}
\caption{\label{fig:result-Xray-flamingo-gasfraction}Mock X-ray gas fractions for FLAMINGO
fiducial (top) and fgas-$8\sigma$ (bottom). The mock consists of eFEDS-like (circles) and CHEX-MATE-like (squares) data points that have been shifted vertically onto the measurement from the FLAMINGO run (black line). Wherever the data points lie above the measured FLAMINGO line, the line is linearly extrapolated (as indicated by the grey lines). The posteriors of the model fitted to the mock data points are shown in colour with mean (dashed) and 68 (dark-coloured) and 95 per cent (light-coloured) ranges.}
\end{figure}

In the right-hand panel of Fig.~\ref{fig:result-HODfixed-flamingo} we plot the suppression of the matter power spectrum due to baryonic feedback. The model shows again a good agreement with the direct measurement from the simulation. We observe a slight shift of 1-2 per cent for the FLAMINGO fiducial, while the agreement is below one per cent for the fgas-8$\sigma$ run. However, in both cases the direct simulation measurement stays well within the 68 per cent posterior contour of the model.

\subsection{X-ray gas fractions}\label{sec:flamingo_xray}
As a next step, we test how well we can recover the suppression of the matter power spectrum assuming only a few data points of the X-ray gas fractions. While such tests have been carried out before \cite[e.g.][]{giri2021emulation, Grandis:2023qwx}, we specifically target the redshift dependence here. When separating data by redshift, we are left with very few data points per bin, so the model extrapolates into mass ranges that are unconstrained.

The mock data for the validation is built from the gas fraction measurements in Ref.~\citep{Bucko:2026eno}, assuming eFEDS- and CHEX-MATE-like data points (see Sec.~\ref{sec:data_xray}). Each of the twelve data points is moved vertically onto the median gas fraction line of the FLAMINGO run while keeping its own mass $M_{500c}$, redshift, and error. Two of the four CHEX-MATE data points, at $\log_{10}M_{500c}\gtrsim15$, lie slightly beyond the mass range of the published FLAMINGO gas fractions. We therefore extend the FLAMINGO curve linearly towards large mass scales to build the mock.

We group the mock points into the four redshift bins of the data (Table~\ref{tab:xray_bins}) and fit them with the X-ray pipeline described in Sec.~\ref{sec:pipeline}. Figure~\ref{fig:result-Xray-flamingo-gasfraction} shows the mock data and the fits for the fiducial (top) and the fgas-$8\sigma$ run (bottom). The model reproduces the mock data points generally well. The measured gas fraction from FLAMINGO remains inside the 68 per cent model contours for most mass ranges, even well beyond the mock data points on which the model is constrained. Beyond the data points, the 68 and 95 per cent bands broaden substantially, especially for the highest redshift bin where there is only one data point. 

\begin{figure}
\centering
\includegraphics[width=0.99\textwidth]{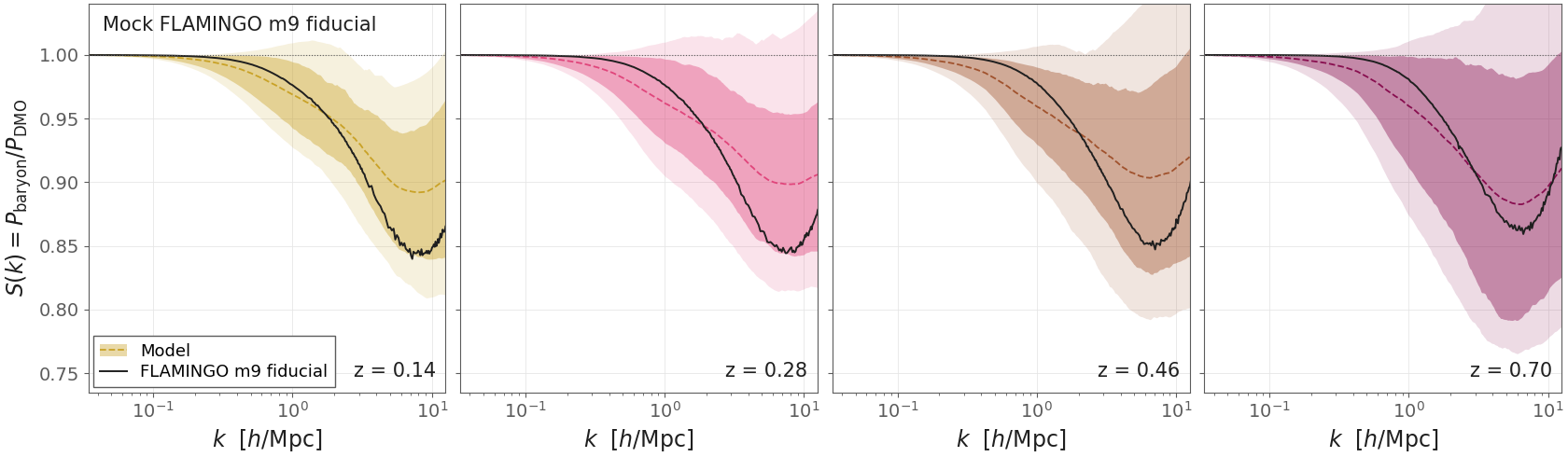}\\
\includegraphics[width=0.99\textwidth]{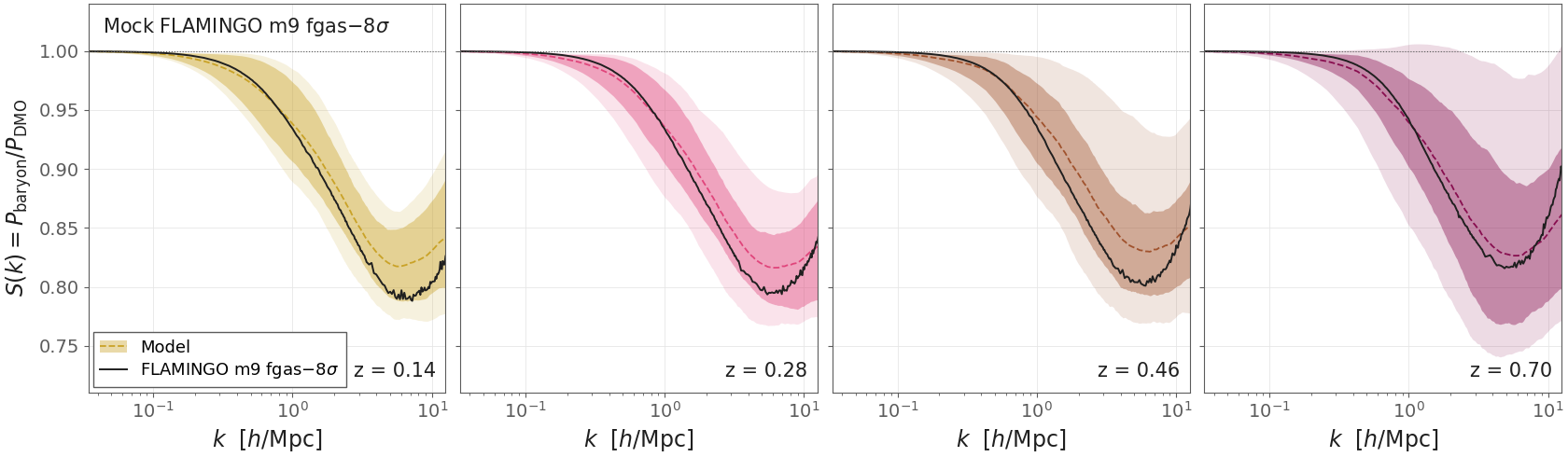}
\caption{\label{fig:result-Xray-flamingo-powerspectrum}Suppression of the matter power spectrum $S(k)$ predicted from the fits of Fig.~\ref{fig:result-Xray-flamingo-gasfraction} (coloured: mean with 68
and 95 per cent ranges), compared with the simulation's own $S(k)$ at the bin's mean redshift
(black line).}
\end{figure}

Figure~\ref{fig:result-Xray-flamingo-powerspectrum} shows the power suppression predicted from the inference analysis on the gas fraction mocks. Not surprisingly, the 68 and 95 per cent posterior ranges are quite broad, especially for the higher-redshift bins. They are also broader for the FLAMINGO fiducial compared to the FLAMINGO fgas-8$\sigma$ mock. This is because in the former case the data points are higher up, closer to the cosmic gas fraction. As most X-ray gas fraction measurements lie at the upper end of the mass range relevant for the power spectrum, the critical model parameter $M_{\rm c}$ remains poorly constrained leaving more variability in the model.  

In all cases, the FLAMINGO measurements of the power suppression stay within the 68 per cent range of our model, confirming the validity of the method. The posteriors are quite broad, which is a direct consequence of the limited number of mock data points and the fact that we include no information about the stellar component.

\begin{figure}
\centering
\includegraphics[width=0.99\textwidth]{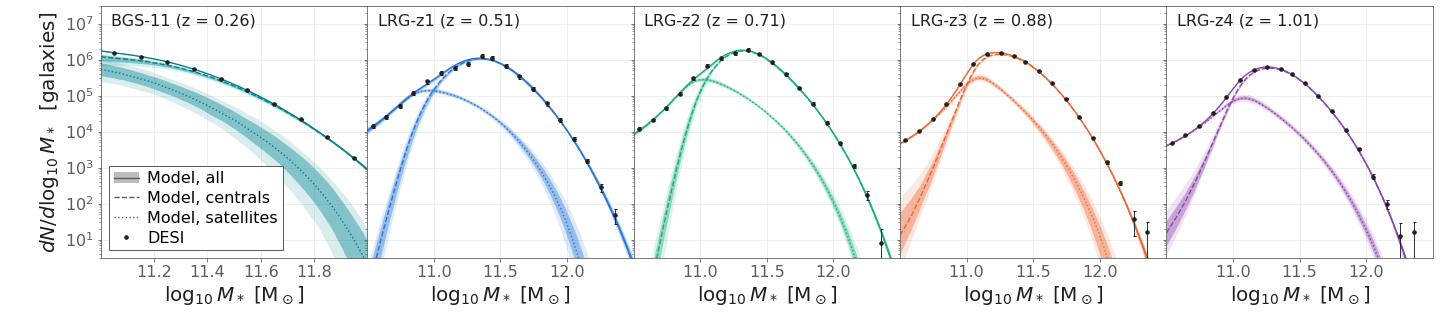}\\
\includegraphics[width=0.99\textwidth]{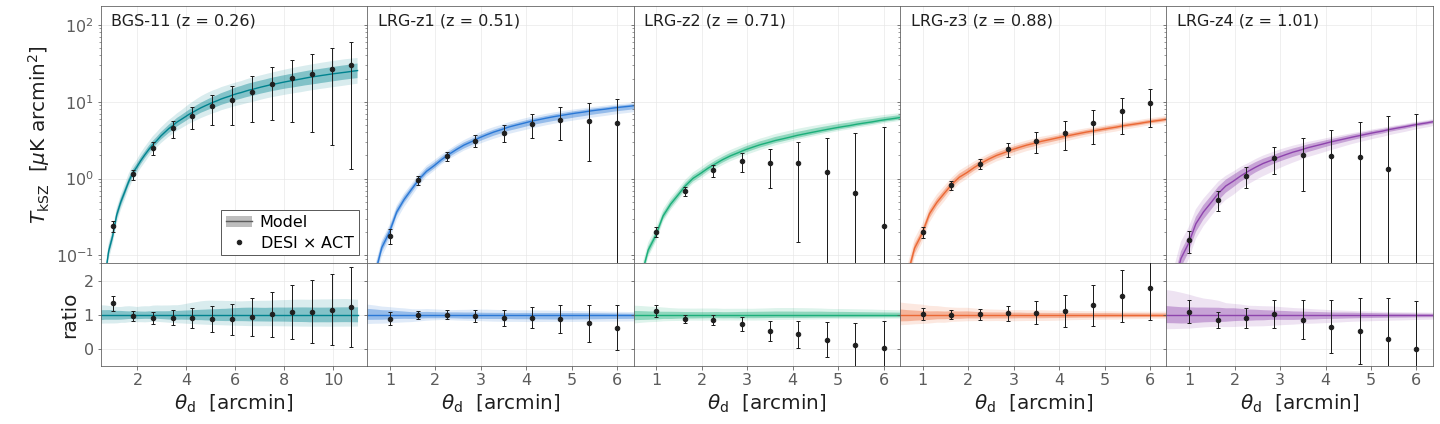}
\caption{\label{fig:fit_DESI} \emph{Top:} stellar-mass histograms of BGS-11 and the four LRG samples (black points) together with the joint fits of all galaxies (solid), centrals (dashed) and
satellites (dotted) including the 68 and 95 per cent contours (coloured bands). \emph{Bottom:} stacked kSZ profiles (black
points) and the fits including 68 and 95 per cent contours (coloured bands).}
\end{figure}

\section{Stacked kSZ profiles from DESI$\times$ACT}\label{sec:results_ksz}
We now investigate kSZ profiles from the Atacama Cosmology Telescope (ACT) stacked around galaxies from the latest DESI data release 2 (DR2). We simultaneously fit the kSZ profiles and the stellar-mass distributions of the galaxies, with the HOD constrained by the external measurements (Sect.~\ref{sec:pipeline}), as validated on FLAMINGO in Sect.~\ref{sec:flamingo_ksz_fixedHOD}. We then apply the model to predict gas fractions and power spectra. 

\subsection{Data description and inference}\label{sec:data_ksz}
We use kSZ data from ACT DR6 \citep{Qu:2026zyh,Hadzhiyska:2026uyq} stacked around different galaxy tracers from the DESI DR2 survey. The tracers consist of the BGS and LRG split into four redshift bins: LRG-z1 from $z=0.4-0.6$, LRG-z2 from $z=0.6-0.8$, LRG-z3 from $z=0.8-0.95$, and LRG-z4 from $z=0.95-1.1$. The mean sample redshifts are $z=0.26$ for BGS and $z=0.51$, $0.71$, $0.88$, and $1.01$ for the different LRG bins. Note that we do not use data from Emission Line Galaxies (ELG) of the DESI sample, although they would open up the study to higher redshifts. First, no HOD model is currently fitted to the ELG galaxy sample. Second, and more importantly, ELG galaxies predominantly live in low-mass haloes, where our bfc model remains largely untested and may fail.

For the same reason, we use only BGS galaxies with $\log M_*>11$ \citep{Hadzhiyska:2026uyq} rather than the full sample down to $\log M_*>10$. This cut at higher stellar mass helps to minimise the number of haloes below $10^{12}$ M$_{\odot}/h$ where our bfc model of the gas and the galactic centre becomes uncertain. For the LRG sample, only a few haloes have masses below $10^{12}$ M$_{\odot}/h$, making additional cuts unnecessary. In our baseline fits, about 9 per cent of the BGS-11 galaxies and less than 1 per cent of the LRGs live in haloes below $10^{12}\,\Msunh$. We checked that these galaxies have a negligible effect on the stacked kSZ signal.

For all samples, we fix the SHMR break at $M_{\rm star}=2.5\times10^{11}\,\Msunh$ (Sec.~\ref{sec:bfc}). BGS-11 reaches the lowest halo masses of our samples, but even there most centrals live in haloes with $M_{\rm h}\gtrsim10\,M_{\rm star}$, where the break changes $f_{\rm cga}$ by less than one per cent. Indeed, freeing $\log M_{\rm star}$ for BGS-11 gives $\log M_{\rm star}=11.38^{+0.16}_{-0.11}$, consistent with the fixed value, and shifts all other parameters by less than $0.3\sigma$.

For each tracer, the HOD model has previously been constrained on external data \citep{Qu:2026zyh,Hadzhiyska:2026uyq}. In the case of the BGS, the HOD was fitted to 2-point CMB lensing data from the same ACT data release. As the CMB lensing data is only sensitive to larger scales, the HOD model parameters remain loosely constrained. However, CMB lensing provides a good measurement of the mean halo mass \citep{Hadzhiyska:2026uyq}.
For the LRG sample, there are three HOD measurements constrained on the two-point galaxy clustering signal. The HODs correspond to the LRG-z1, LRG-z2, and the combined LRG-z3 and LRG-z4 samples. In contrast to the BGS, the HOD parameters from the LRG samples are strongly constrained. However, their accuracy at small scales remains uncertain, since the split into centrals and satellites comes from the one-halo regime of the clustering signal. In the baseline analysis presented here, we use the HOD parameters of Table~\ref{tab:samples} as priors. In an alternative approach (presented in Appendix~\ref{app:freeHOD}) we leave the HOD free and only use the mean halo mass to constrain the sample.
Table~\ref{tab:samples} summarises the LRG and BGS samples, including mean redshift, sample size, HOD parameters, and mean halo masses.

\begin{table}
\centering
\setlength{\tabcolsep}{2pt}
\begin{tabular*}{\textwidth}{@{\extracolsep{\fill}}lcccccccc}
\hline
Sample & $z$ & $N_{\rm gal}$ & $\log M_{\rm min}$ & $\sigma_{\log M}$ & $\kappa$ & $\log M_1$ & $\alpha$ & $\log\langle M_{\rm h}\rangle$\\
\hline
LRG-z1 & 0.51 & 566\,147 & 12.622(10) & 0.017(30) & 1.271(116) & 13.760(17) & 1.016(32) & 13.35(10)\\
LRG-z2 & 0.71 & 829\,558 & 12.611(3)  & 0.035(12) & 0.656(99)  & 13.715(9)  & 1.105(27) & 13.28(10)\\
LRG-z3 & 0.88 & 683\,238 & 12.766(35) & 0.294(30) & 0.203(84)  & 13.798(28) & 1.077(28) & 13.18(11)\\
LRG-z4 & 1.01 & 276\,587 & 12.766(35) & 0.294(30) & 0.203(84)  & 13.798(28) & 1.077(28) & 13.13(11)\\
BGS-11 & 0.26 & 468\,654 & $12.31^{+0.43}_{-0.34}$ & $0.53^{+0.32}_{-0.35}$ & $1.25^{+0.86}_{-0.85}$ & $12.83^{+0.59}_{-0.58}$ & $1.36^{+0.36}_{-0.51}$ & $13.51^{+0.12}_{-0.13}$\\
\hline
\end{tabular*}
\caption{\label{tab:samples} Galaxy samples with mean redshift ($z$), number of galaxies ($N_{\rm gal}$), HOD parameters ($\log M_{\rm min}$, $\sigma_{\log M}$, $\kappa$, $\log M_1$, $\alpha$), and the mean halo mass ($\log\langle M_{\rm h}\rangle$) obtained from Refs.~\cite{Qu:2026zyh} and \cite{Hadzhiyska:2026uyq}. For LRG, the HOD values are best fits with symmetric errors (LRG-z3 and LRG-z4 share one HOD), and $\log\langle M_{\rm h}\rangle$ is computed from the HOD on our mass function, with a systematic error of 0.1~dex added; for BGS-11 the HOD values are the medians and 68 per cent ranges of the marginalised posteriors, and $\log\langle M_{\rm h}\rangle$ is the CMB-lensing measurement.}
\end{table}

We simultaneously fit our model to the stacked kSZ profiles from ACT and the galaxy histograms from DESI. The resulting posteriors are plotted in Fig.~\ref{fig:fit_DESI}. The top row shows the galaxy histograms of the samples as a function of stellar mass with the data as black data points, and the model fits with 68 and 95 per cent errors in colour. The coloured solid, dashed, and dotted lines (with corresponding error bands) show the total, central, and satellite counts. Note that only the total count is used in the fitting procedure.

The total histograms are fitted very well for all samples. For the LRG samples, the tight HOD priors also pin down the satellites, which make up 13--16 per cent of the galaxies and dominate the low-mass end of the histograms, below the cut-off of the central occupation. For BGS-11, whose HOD is only loosely constrained by the CMB lensing, the number of satellites remains uncertain.

The bottom row of Fig.~\ref{fig:fit_DESI} shows the kSZ profiles from ACT (black data points) compared to the fit of our model (coloured bands). Visually, the fits look very good at small angular scales. Further out and depending on the sample, the model deviates somewhat from the data. However, the outermost data points are misleading, as they are strongly correlated. For LRG-z2 and LRG-z4, the outermost data points decrease with aperture, which cannot happen for a positive gas profile that decreases with radius.

\begin{figure}
\centering
\includegraphics[width=\textwidth]{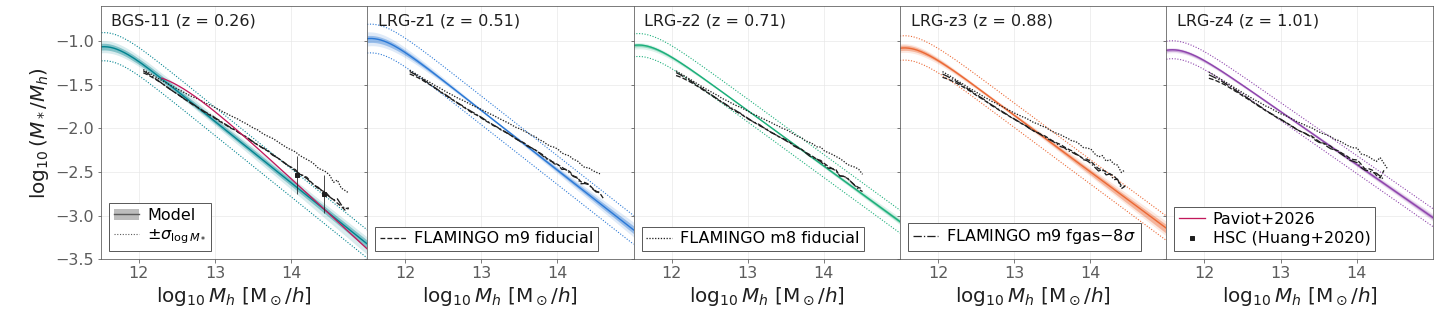}\\
\includegraphics[width=\textwidth]{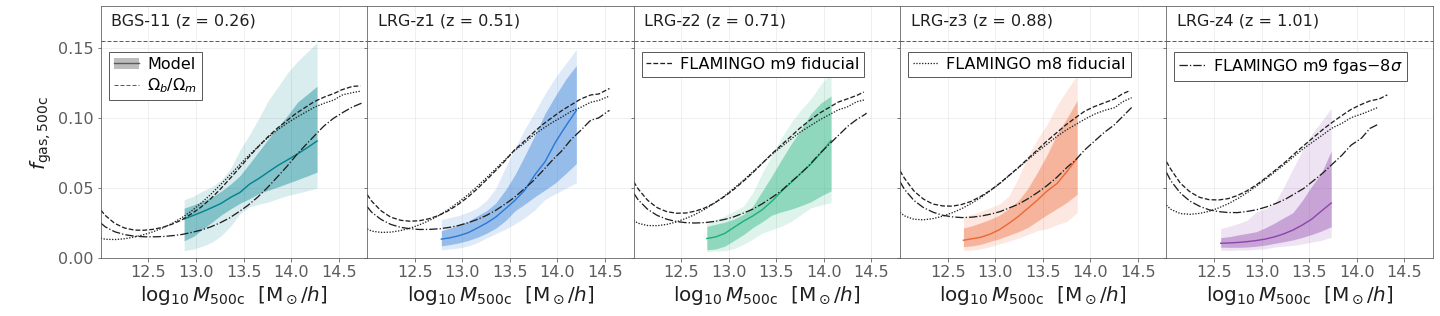}\\
\includegraphics[width=\textwidth]{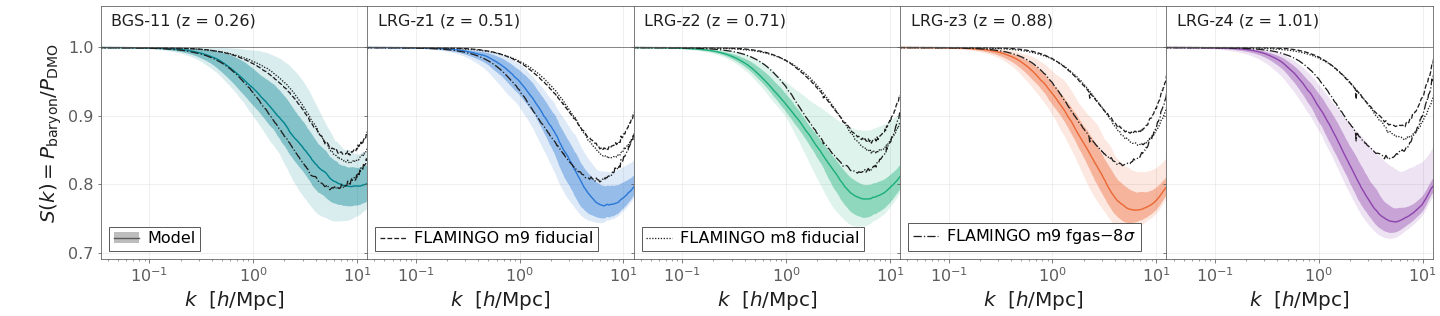}
\caption{\label{fig:result_DESI} Predictions from the joint fits to the kSZ profile and the galaxy mass histogram for the five DESI galaxy samples. \emph{Top:} stellar-to-halo mass ratio of the central galaxies (median line with 68 and 95 per cent ranges in colour). The scatter $\pm\sigma_{\log M_*}$ is added as dotted coloured lines. For reference, we also show results from the FLAMINGO simulations and weak-lensing measurements from Refs.~\cite{Paviot:2026rkq} and \cite{Huang_2019}. \emph{Middle:} prediction of the gas fractions as a function of halo mass. Note that we only show halo masses that carry the central 68 per cent of the stacked kSZ signal. \emph{Bottom:} predicted suppression of the matter power spectrum. In all panels we show the FLAMINGO fiducial and fgas-$8\sigma$ as black lines.}
\end{figure}

\subsection{Stellar-to-halo mass relation}\label{sec:results_SHMR}
As a first step, we will use the inference chains run on the different samples to calculate the stellar-to-halo mass relations (SHMR). While constraining the SHMR is not a primary goal of this analysis, it is interesting to see whether the results agree with other analyses of comparable galaxy surveys.

The SHMR is plotted in the top row of Fig.~\ref{fig:result_DESI}. We show the posterior range around the median with 68 and 95 per cent contours that are obtained by randomly drawing models out of the chain. Next to the contours, we also indicate the range given by $\pm\sigma_{\log M_*}$ (dotted coloured lines), which shows how much the stellar masses of central galaxies spread at a fixed halo mass. We also include results from the FLAMINGO simulations and from HSC \citep{Huang_2019} and UNIONS \citep{Paviot:2026rkq} weak-lensing data for reference. Although our pipeline can constrain the SHMR, its exact value has only a subdominant effect on other statistics, such as the gas fraction or power suppression.

\subsection{Gas fractions}\label{sec:results_fgas}
As a next step, we investigate the gas fraction as a function of $M_{\rm 500}$. Note that in contrast to our X-ray analysis, the gas fraction includes the inner gas component as well (see Eq.~\ref{eq:fgas500B}). This is because the kSZ signal is sensitive to all the ionised gas independently of its temperature. 

Since the gas fractions are constrained by the kSZ profile, we determine the range of influence by plotting the central mass range that contributes 68 per cent to the full kSZ signal. Haloes with smaller and larger masses may still be in the stack, but their contribution is minor.

The resulting gas fractions of the different samples are shown in the middle row of Fig.~\ref{fig:result_DESI}. For the LRG samples, they lie around or below those of the FLAMINGO fgas-8$\sigma$ run, while the one from the BGS-11 sample lies between the fiducial and the fgas-8$\sigma$ runs. This confirms that kSZ profiles from ACT prefer strong feedback \citep{McCarthy:2024tvp, DES:2024iny, Hadzhiyska:2024qsl, Kovac:2025aaa,Siegel:2025ivd} and provides a first hint of increasing feedback towards higher redshifts.

\subsection{Matter power spectrum}\label{sec:results_pk}
We finally predict the suppression of the matter power spectrum, $S(k)=P_{\rm baryon}/P_{\rm DMO}$, for the different samples. We use an updated version of \textsc{BCemu} \citep{giri2021emulation}, an emulator based on the bfc model of \citep{Schneider:2025zca}. The emulator has a range in $N_*\in[0,0.05]$ which is not always sufficient to contain our fits. For each draw we therefore use the stellar parameters within the emulator's range that best match the draw's stellar fractions $f_{\rm cga}$ and $f_{\rm star}$ over $\log M_{200c}\in[13,15]$. We checked that this approximation has a negligible influence on the final power suppression as it depends only weakly on the stellar parameters.

The resulting suppressions of the matter power spectrum of our samples are shown in the bottom row of Fig.~\ref{fig:result_DESI}. A comparison with the FLAMINGO simulations shows that the suppression of BGS-11 lies between the fiducial and the fgas-8$\sigma$ runs, consistent with fgas-8$\sigma$ at the $\sim 68$ per cent level and with fiducial at the $\sim 95$ per cent level. The suppression of LRG-z1 is similar but slightly more constraining with FLAMINGO fiducial now lying slightly outside of the 95 per cent contours. The bins LRG-z2 and LRG-z4 favour a suppression that is somewhat stronger than that of the fgas-8$\sigma$ run, which, however, remains within the 95 per cent range except at the smallest scales. Finally, the suppression of LRG-z4 lies significantly below the fgas-8$\sigma$ line, preferring a stronger suppression.

\section{Results from the X-ray gas fractions}\label{sec:results_xray}
Let us turn our attention towards X-ray observations, which are another tracer of gas around galaxy groups and clusters. In a recent study, Bucko et al.~\citep{Bucko:2026eno} used X-ray count rates from XMM-Newton \cite{CHEX-MATE:2020bie} and eROSITA \cite{Liu:2021ewv} to measure gas fractions at different halo masses and redshifts. In this paper, we have a closer look at the redshift evolution of these gas fractions and connect them to baryonic feedback. Similar to the previous section, we first present the data before discussing the process of inference and the resulting prediction of the suppression in the power spectrum.

\subsection{Data description and inference}\label{sec:data_xray}
We use the gas fractions of groups and clusters from two
X-ray samples published in Ref.~\cite{Bucko:2026eno}. The eFEDS sample consists of X-ray-selected systems of the $\sim140\,{\rm deg}^2$
eROSITA Final Equatorial-Depth Survey \citep{Brunner:2021hto,Liu:2021ewv}, with masses from a joint modelling of the X-ray
count rates and HSC weak-lensing shear profiles \citep{Chiu:2021wst}. After weighting by the
inverse selection probability and removing outliers, 432 systems with
$M_{500c}>2\times10^{13}\,M_\odot$ and $z<0.8$ remain; their luminosity profiles \citep{Bahar:2021hpi} are stacked in eight bins, five at $z<0.4$ and three at $0.4<z<0.8$, with median masses
between $3\times10^{13}$ and $2.6\times10^{14}\,M_\odot$. The CHEX-MATE sample \citep{CHEX-MATE:2020bie}
consists of 116 clusters selected by their Planck SZ signal \citep{Planck:2015koh} and observed with XMM-Newton, at
$z=0.05$--0.6 and with SZ masses of $1$--$13\times10^{14}\,M_\odot$; their density profiles are
stacked in four bins, three in mass at $z<0.33$ and one at higher redshift (median $z=0.43$). The
total masses of CHEX-MATE follow from the SZ masses with a hydrostatic-mass bias that is fitted
together with the profiles. In each bin, Ref.~\cite{Bucko:2026eno} fit bfc gas profiles to the
stacked X-ray profiles and quote the median and the 16--84 per cent range of $f_{\rm hga,500c}$,
which we use as data.
Two caveats should be kept in mind: the two lowest-mass eFEDS bins are strongly affected by the
selection, and all hot gas fractions depend on the calibration of the total halo mass.

\begin{table}
\centering
\small
\begin{tabular*}{\textwidth}{@{\extracolsep{\fill}}lccccc}
\hline
bin & $z$ range & $\bar z$ & $\log M_{500c}$ [$M_\odot$] & eFEDS & CHEX-MATE\\
\hline
1 & 0.075 -- 0.211 & 0.14 & 13.4 -- 14.7 & 1, 2    & 1, 2\\
2 & 0.234 -- 0.318 & 0.28 & 13.9 -- 15.1 & 3, 4, 5 & 3\\
3 & 0.430 -- 0.483 & 0.46 & 14.1 -- 15.1 & 6, 7    & 4\\
4 & 0.697        & 0.70 & 14.3       & 8       & --\\
\hline
\end{tabular*}
\caption{\label{tab:xray_bins} Gas fraction data points from Ref.~\cite{Bucko:2026eno} separated into 4 redshift bins. We specify the redshift range ($z$ range), mean redshift ($\bar z$), halo mass range ($\log M_{500c}$), as well as the eFEDS and CHEX-MATE data bin number as specified in Ref.~\cite{Bucko:2026eno}.}
\end{table}

We split the twelve data points into four redshift bins (Table~\ref{tab:xray_bins}), which we
fit separately with the X-ray pipeline. The model is evaluated for
each point at its own specific redshift. The stellar parameters other than $N_{\rm star}$ are taken from the DESI fit
closest in redshift: BGS-11 for the two lowest bins, LRG-z1 and LRG-z2 for the two others. The parameter $N_{\rm star}$ is varied over a flat
prior $\pm0.3$~dex around the DESI median, i.e.\ a
factor of two in stellar mass. We choose this wide prior because we have no information on the stellar content of these X-ray- and SZ-selected systems. The range broadly covers the stellar fractions of groups and clusters from the literature
\citep{Kravtsov:2014sra,Gonzalez:2013awy,DES:2017pjh}.

\begin{figure}
\centering
\includegraphics[width=0.99\textwidth]{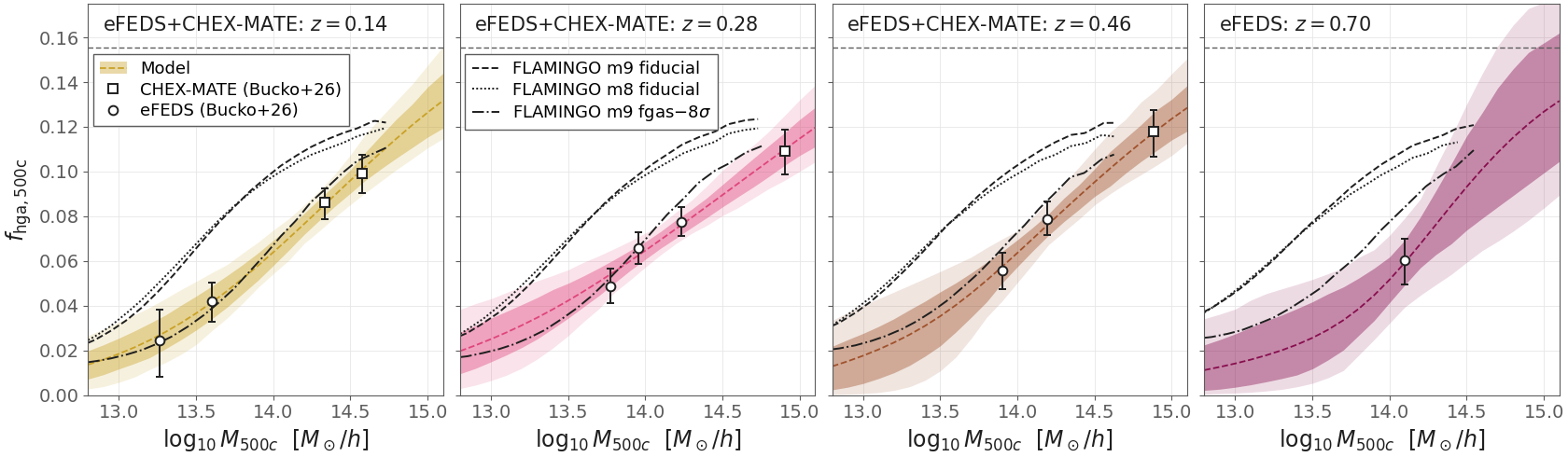}\\
\includegraphics[width=0.99\textwidth]{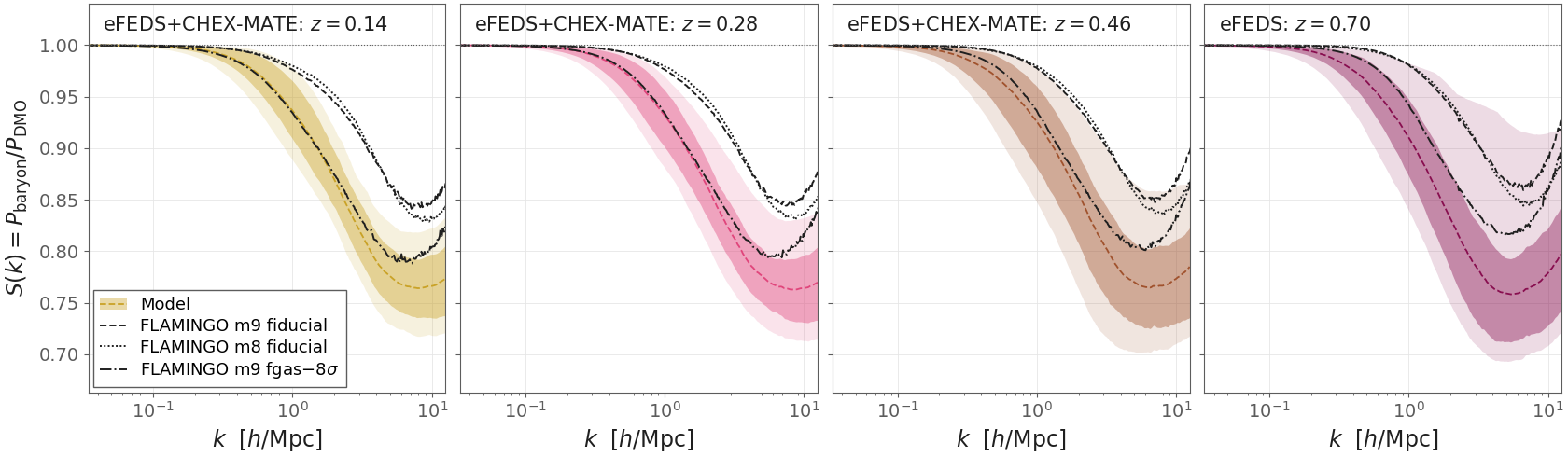}
\caption{\label{fig:result-Xray} \emph{Top:} X-ray hot gas fractions from eFEDS (circles) and CHEX-MATE (squares) in the four redshift bins of Table~\ref{tab:xray_bins} \citep[see Ref.][]{Bucko:2026eno}. The coloured dashed lines surrounded by bands show the mean as well as the 68 and 95 per cent ranges of the model fits. The black lines correspond to the results from simulations. \emph{Bottom:} resulting suppression of the matter power spectrum compared with FLAMINGO fiducial and fgas-$8\sigma$.}
\end{figure}

We perform an inference analysis for each of the four redshift bins. The data as well as the resulting fits are shown in the top row of Fig.~\ref{fig:result-Xray}. Not surprisingly, the model reproduces the
data in all bins. As already pointed out in Ref.~\citep{Bucko:2026eno} the gas fractions are broadly consistent with lie well below those of the FLAMINGO fiducial run at all masses. At the lower two redshift bins ($z=0.14$ and 0.28) they are fully consistent with the gas fraction from the FLAMINGO fgas-$8\sigma$ run. At the redshift bins 3 ($z=0.46$) and 4 ($z=0.70$) the eFEDS points lie $\sim 1\sigma$ and $\sim 2\sigma$ below the fgas-$8\sigma$ results.

\subsection{Power spectra}\label{sec:results_xray_pk}

The bottom row of Fig.~\ref{fig:result-Xray} shows the power suppression predicted from the fits to the X-ray gas fractions. In the three lower redshift bins, the suppression is fully consistent with that of FLAMINGO fgas-$8\sigma$, except at very small scales beyond $k\sim 5$ $h$/Mpc where the stellar component becomes important, and the simulations are known to be not fully converged. At the highest redshift bin, the suppression is stronger than FLAMINGO fgas-$8\sigma$, which, however, stays within the 95 per cent range of the posterior. The FLAMINGO fiducial run, on the other hand, is disfavoured in all redshift bins. 

Note that the uncertainties on the power suppression grow towards high redshifts as the number of data points decreases. At the highest redshift bin ($z=0.70$), where we only have a single eFEDS data point, the resulting 95 per cent range is broad, marginally including both FLAMINGO simulations.

\section{Redshift evolution of feedback}\label{sec:results_z}
After inspecting the different samples individually, we study the redshift dependence of the gas fraction and the power spectrum more closely. We combine the kSZ and X-ray results and investigate to what extent they agree in amplitude and in their redshift evolution.

\begin{figure}
\centering
\includegraphics[width=0.99\textwidth]{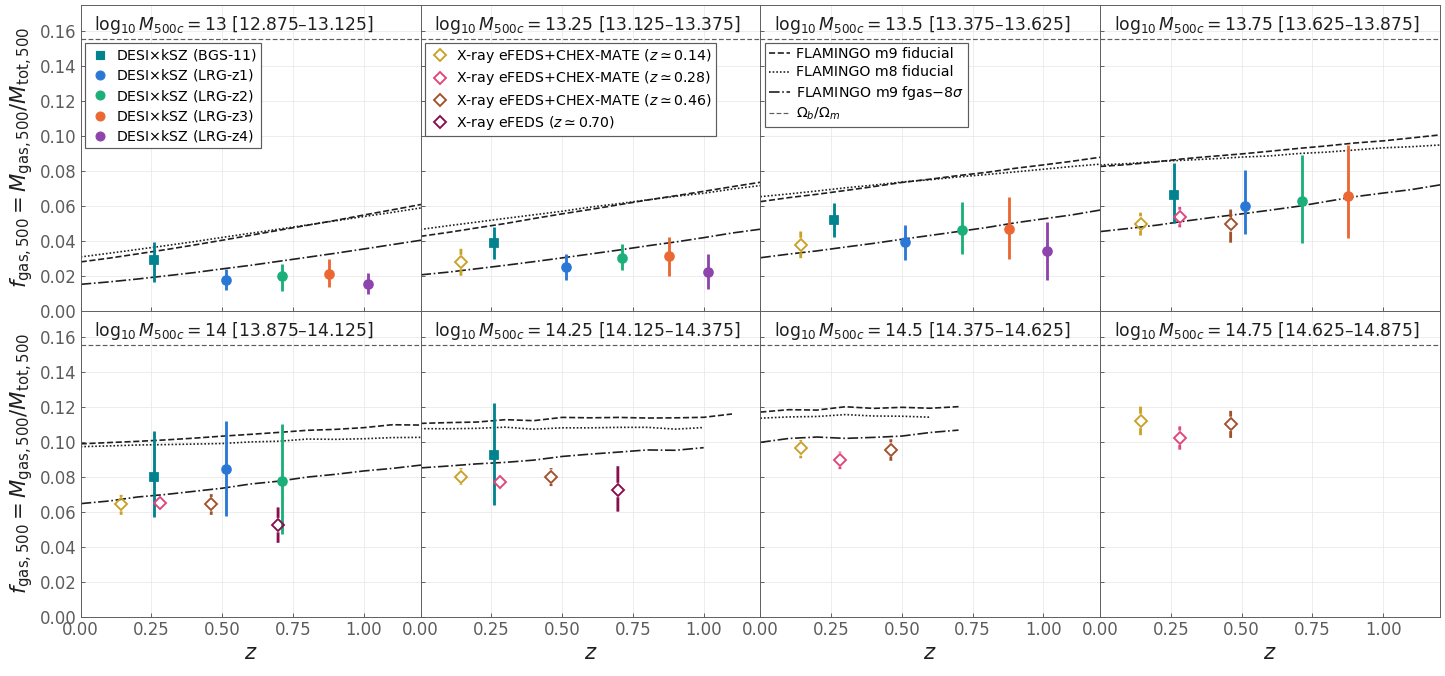}
\caption{\label{fig:fgas_zevol} Gas fraction $f_{\rm gas,500}$ as a function of redshift for fixed bins in $\log_{10}M_{\rm 500c}$ between 13 and 14.75 (in $M_{\odot}/h$). All data points are drawn from the model posteriors. The kSZ points (filled squares and circles) lie inside the halo-mass range that carries the central 68 per cent of the sample's kSZ signal. The X-ray points (empty diamonds) are only shown if they lie within the mass range where there is X-ray data (with a tolerance of 0.25~dex on both sides). The redshift evolution of the FLAMINGO simulations is shown as black lines where available.}
\end{figure}

Fig.~\ref{fig:fgas_zevol} shows the total gas fraction from the inference analysis against redshift at eight halo-mass bins between $M_{500c}=10^{13}$ and $6\times10^{14}$ M$_{\odot}/h$. Filled and empty coloured data points correspond to the results from the inference analysis on kSZ and X-ray data. Black lines show results from hydrodynamical simulations for comparison. In each panel the kSZ measurements are only shown when the mass lies within the range that carries the central 68 per cent of the sample's kSZ signal. The X-ray measurements are shown if they lie in between the original eFEDS and CHEX-MATE data points or no more than 0.25~dex outside. These restrictions prevent an over-interpretation of the data in a regime where the model extrapolates outside of the range where it is directly constrained by data. 

All total gas fractions in Fig.~\ref{fig:fgas_zevol} contain both the inner gas (iga) and the hot outer gas (hga) components. This is in contrast to Fig.~\ref{fig:result-Xray} where we only plot the X-ray-emitting gas, i.e. the hga component. Note, however, that the inner gas is sub-dominant, only contributing to a very minor shift of the gas fractions that is hardly visible in the plot. 

A closer inspection of Fig.~\ref{fig:fgas_zevol} reveals a few noteworthy facts. First of all, both measurements lie around or slightly below the predictions from FLAMINGO fgas-8$\sigma$. This confirms our previous findings using similar data products \citep{Kovac:2025aaa, Bucko:2026eno}. Second, and more importantly, the gas fractions stay constant over the redshift range. This is in some tension with the results from FLAMINGO which predict rising gas fractions with redshift for all mass bins.

The kSZ and X-ray data have very different origins and different potential systematics. They also probe different regimes, with the kSZ profiles covering halo masses at a few times $10^{13}$ M$_{\odot}/h$ and the X-ray data at a few times  $10^{14}$ M$_{\odot}/h$. However, they have an overlapping mass window at around 5-$10\times10^{13}$ M$_{\odot}/h$, where they broadly agree within their uncertainties, with the kSZ gas fractions lying somewhat above the X-ray ones.

\begin{figure}
\centering
\includegraphics[width=0.99\textwidth]{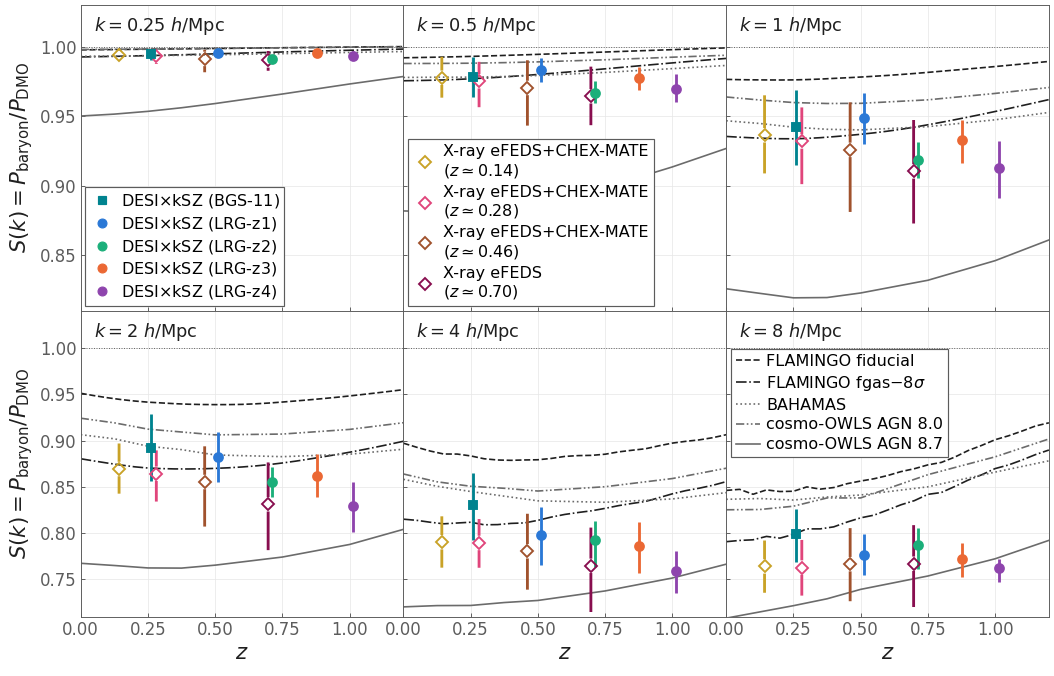}
\caption{\label{fig:pk_zevol} Suppression of the matter power spectrum as a function of redshift for fixed $k$-modes. Filled and empty symbols show the DESI$\times$kSZ and X-ray measurements, black lines refer to hydrodynamical simulations from FLAMINGO \citep{Schaller:2024jiq}, BAHAMAS \citep{McCarthy:2016mry} and cosmo-OWLS \citep{LeBrun:2013ywa}.}
\end{figure}

In Figure~\ref{fig:pk_zevol} we plot the suppression of the matter power spectrum as a function of redshift at six different wavenumbers between $k=0.25$ h/Mpc and $k=8$ h/Mpc (evenly distributed in log-space). Filled and empty coloured symbols again correspond to the kSZ and X-ray measurements, black lines show results from hydrodynamical simulations for comparison. 

The suppression of the power spectrum leads to conclusions similar to those from the gas fractions. The measured suppression is strong, agreeing with or going beyond the results of FLAMINGO fgas-8$\sigma$ at all wave-modes. Although this points to strong baryonic feedback, we note that it remains weaker than some of the strongest simulation models such as cosmo-OWLS AGN 8.7 \citep{LeBrun:2013ywa}. Regarding the redshift evolution, the measured depth of the suppression tends to increase from $z\simeq0$ to 1, albeit with some scatter between the data points. The simulations show little redshift evolution at small $k$ and a slight weakening of the suppression at $k\gtrsim4\,h\,{\rm Mpc}^{-1}$.

Comparing the kSZ with the X-ray measurements, we find a consistent picture over all redshifts and $k$-modes. The probes agree with each other within their uncertainties. Both consistently point to feedback that is at least as strong as in FLAMINGO fgas-$8\sigma$ at $z\lesssim0.3$, becoming slightly stronger towards $z\sim1$ in contrast to most hydrodynamical simulations.

In summary, both the kSZ and the X-ray observations point towards gas fractions that remain roughly constant with redshift, while the inferred suppression of the matter power spectrum becomes stronger towards higher redshifts. Although this may seem surprising at first, the two findings are fully consistent: constant bfc gas parameters ($M_c$, $\mu$, $\delta$) yield gas fractions that barely change with redshift at fixed halo mass, while the power suppression still grows with redshift. The reason is that, at a given scale, the matter power spectrum at higher redshift is dominated by less massive haloes, since the most massive ones have not formed yet. These smaller haloes have ejected a larger fraction of their gas and therefore cause a stronger suppression. In Appendix~\ref{app:parameter_zevol} we study the redshift dependence of the bfc gas parameters directly and find no evidence for an evolution within the current uncertainties.

\section{Conclusions}\label{sec:conclusions}
In this paper we have investigated the redshift dependence of baryonic feedback between $z\approx0.1$ and 1 with two independent probes of the gas around haloes: the kSZ profiles from ACT DR6 stacked around DESI DR2 galaxies of the BGS and LRG samples, and the X-ray gas fractions from eFEDS and CHEX-MATE. Both data sets are modelled with the baryonification framework. For the kSZ signal, we furthermore built a self-consistent model of the galaxy-halo connection, which includes the satellite galaxies of the stack and uses the stellar-mass distribution of the stacked galaxies as an additional constraint. 

Before applying our modelling pipelines to real data, we validated them against the FLAMINGO fiducial and fgas-8$\sigma$ hydrodynamical simulations. We created realistic mock data sets from these simulations and showed that our model successfully reproduces key statistics such as the gas fractions at $r_{500c}$ and the baryon-induced suppression of the matter power spectrum. The main conclusions of the paper are the following:
\begin{itemize}
\item The kSZ profiles stacked around DESI galaxies cover a redshift range between $z=0.1$ $1.1$ consistently showing strong baryonic feedback. The inferred gas fractions and suppression of the power spectrum agree with the FLAMINGO fgas-8$\sigma$ simulation to within 1-2$\sigma$ for all samples, except the highest redshift bin (LRG-z4). LRG-z4 prefers even lower gas fractions and a stronger power suppression, deviating from FLAMINGO fgas-8$\sigma$ by about 2$\sigma$ in the suppression and by up to 2--3$\sigma$ in the gas fractions of the least massive haloes (see Sec.~\ref{sec:results_ksz}).
\item The feedback suppression effect measured from the X-ray gas fractions agrees well with the results from the kSZ profiles. For both the gas fraction and the power suppression, the X-ray results favour slightly stronger feedback compared to kSZ, with the difference staying well below  1$\sigma$ (see Sec.~\ref{sec:results_xray}).
\item We see no evidence that feedback weakens towards higher redshift. The bfc gas parameters are consistent with no redshift evolution (see Appendix~\ref{app:parameter_zevol}), and the gas fractions at fixed halo mass remain roughly constant. The power suppression, on the other hand, becomes slightly stronger from $z=0.1$ to $1$ for both the kSZ and X-ray results (see Sec.~\ref{sec:results_z}). This is expected for constant model parameters, since less massive haloes with lower gas fractions dominate the power spectrum at higher redshift. These findings are at odds with hydrodynamical simulations, which generally predict a weakening of the suppression towards higher redshift \citep{vanDaalen:2011xb,Springel:2017tpz,Chisari:2018prw,Schaller:2024jiq}.
\end{itemize}
The two probes are subject to potential systematics that are largely independent of each other, making their agreement encouraging. For the kSZ signal, the main uncertainty is the galaxy-halo connection, in particular the HOD parametrisation. To mitigate this problem, we have carried out an alternative analysis where the HOD parameters are left free, and the mean halo mass is added to the likelihood instead (see Appendix~\ref{app:freeHOD}). We obtain very similar conclusions regarding the strength of feedback, which is encouraging. As a caveat, it should be mentioned that these two analysis pipelines are not independent as the mean halo masses of the LRG samples are estimated on the basis of the same HOD. 

Further sources of uncertainty of the kSZ pipeline are the velocity normalisation of the stacked signal \citep{Guachalla:2023lbx,Ondaro-Mallea:2026gkv} and the distribution of the satellites within their hosts \citep{Ondaro-Mallea:2026kqb}. A more detailed analysis of these uncertainties will become possible once the DESI DR2 galaxy samples become publicly available.

The main uncertainties related to the X-ray data are the cluster selection function, de-projection effects, and the calibration of the total masses. Many groups and clusters of the eFEDS sample are close to the detection limit and could therefore potentially be biased. We leave an independent analysis of the X-ray maps with a full forward model for future work.

Finally, it is important to note that the redshift trends found in this paper are restricted to the rather narrow range $z\sim0$--1 and rely on few data points per redshift bin. Deeper CMB maps from the Simons Observatory \citep{SimonsObservatory:2018koc}, further DESI data and X-ray samples from the eROSITA all-sky survey \citep{eROSITA:2024oyj} will extend both probes in halo mass and redshift, allowing for a more precise test of the redshift dependence of baryonic feedback processes.

\section*{Acknowledgments}
AN acknowledges support from the European Research Council (ERC) under the European Union’s Horizon 2020 research and innovation programme with Grant agreement No. 101163128. SKG acknowledges support from the Olle Engkvist Stiftelse (grant no. 232-0238).

\appendix

\section{kSZ results with free HOD parameters}\label{app:freeHOD}
In the baseline kSZ pipeline we directly use the published HOD measurements of the DESI samples in the analysis (see Table~\ref{tab:samples} in the main text). These HODs are obtained from halo-model fits to the projected galaxy clustering for the LRG sample and to the cross-correlation with CMB lensing for the case of the BGS. The HOD parameters from the LRG samples are very strongly constrained and could be systematically biased due to inaccuracies related to the small-scale modelling. The HOD from the BGS, on the other hand, is very weakly constrained and therefore not independent of prior choices. In both cases a measurement of the sample's mean halo mass (instead of individual HOD parameters) may be more robust as it is set by the amplitude of the signal on large scales, i.e.\ by the linear halo bias $b(M_h)$. The split of the galaxies into centrals and satellites, on the other hand, is constrained by the one-halo regime on small scales, where the HOD model is least reliable. Moreover, the HOD prescription itself is a simplification and ignores effects such as assembly bias or the details of the subhalo population.

\begin{figure}
\centering
\includegraphics[width=0.99\textwidth]{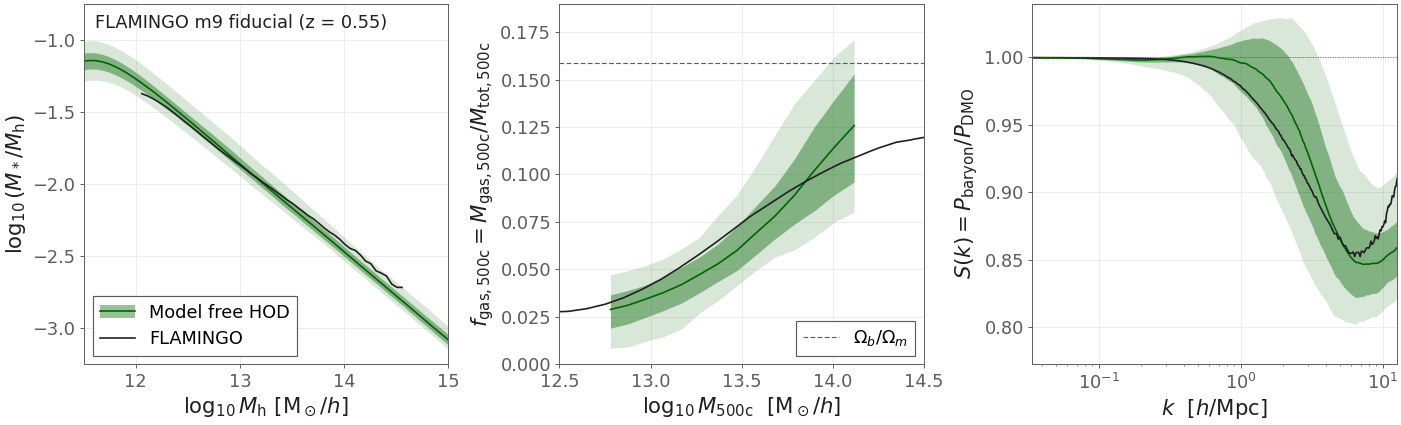}\\
\includegraphics[width=0.99\textwidth]{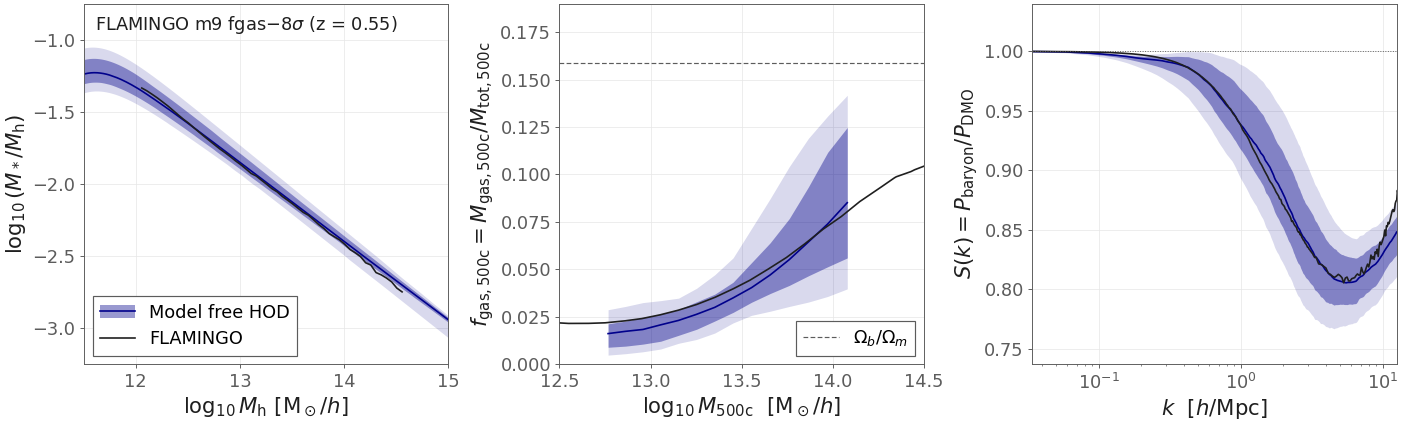}
\caption{\label{fig:result-HODfree-flamingo} Same as Fig.~\ref{fig:result-HODfixed-flamingo} but for a model that has free HOD parameters but is additionally constrained on the mean halo mass of the stack.}
\end{figure}

In this Appendix we repeat the kSZ analysis following an alternative approach. We include the mean halo mass of each galaxy sample in the likelihood, and we keep the five HOD parameters free within large flat priors. For the BGS the mean halo mass is directly obtained from Ref.~\cite{Hadzhiyska:2026uyq}. For each LRG sample it is calculated by integrating the occupation numbers times the halo mass function over halo mass. The errors on the mass are propagated from the errors on the occupation numbers. In addition, we have added a systematic error of 0.1~dex representing uncertainties related to the halo mass function (see Sec.~\ref{sec:pipeline}).

\subsection{Validation with FLAMINGO}\label{app:freeHOD_flamingo}
We test the free-HOD approach on the FLAMINGO mocks of Sec.~\ref{sec:flamingo_ksz_fixedHOD}. As the mean halo mass we use the mean mass $\log\langle M_{500c}/M_\odot\rangle=13.34$ quoted in Ref.~\cite{McCarthy:2024tvp}. For the other mock data (i.e. the kSZ profiles and galaxy mass histograms) we follow the baseline analysis described in the main text.

\begin{figure}
\centering
\includegraphics[width=0.99\textwidth]{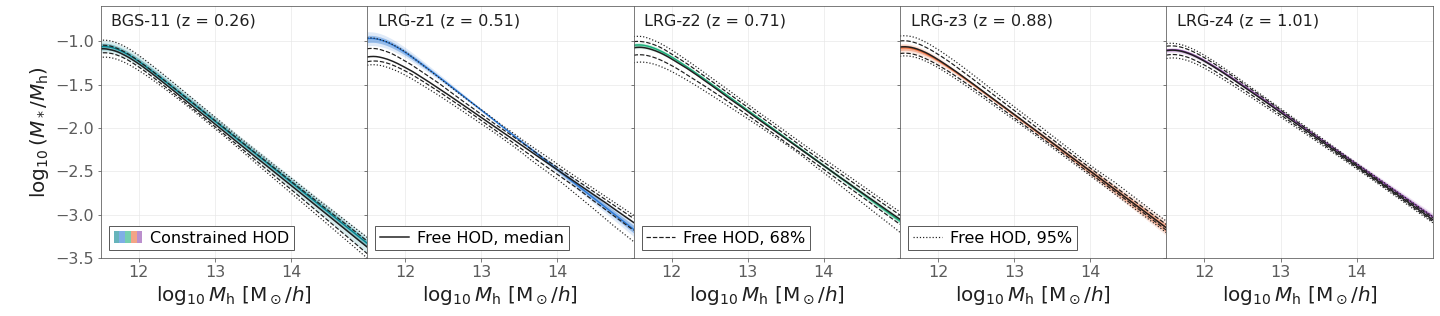}\\
\includegraphics[width=0.99\textwidth]{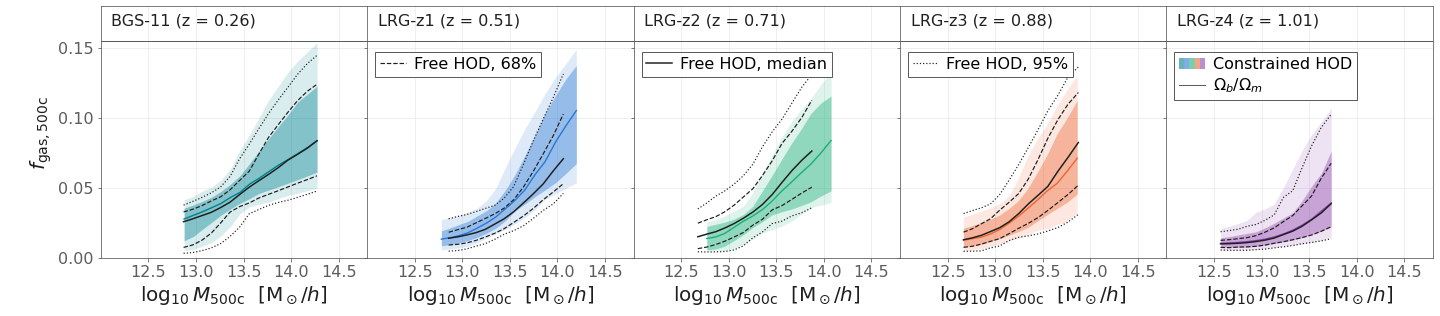}\\
\includegraphics[width=0.99\textwidth]{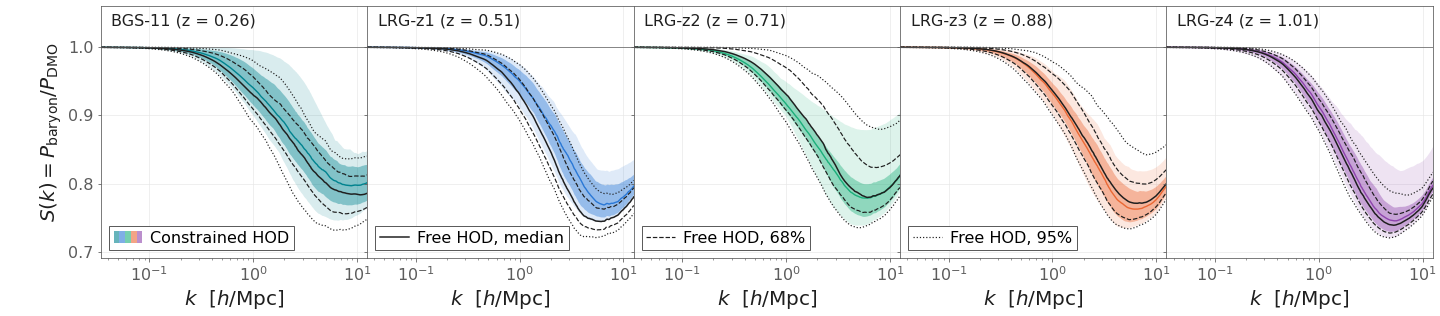}\\
\caption{\label{fig:freeHOD_vs_constrainedHOD} Comparison of the baseline model, with the HOD parameters constrained by the published HODs (coloured: median with 68 and 95 per cent ranges), and the model with free HOD parameters constrained by the mean halo mass (black lines: median solid, 68 per cent range dashed, 95 per cent range dotted). \emph{Top:} stellar-to-halo mass relation; \emph{middle:} gas fractions over the halo masses that carry the central 68 per cent of each model's kSZ signal; \emph{bottom:} power suppression.}
\end{figure}

The resulting stellar-to-halo mass relation (SHMR), gas fraction and matter power suppression are shown in Fig.~\ref{fig:result-HODfree-flamingo}. We find generally good agreement between our analysis and the direct simulation results. The SHMR remains within the 95 per cent contours over all mass ranges for both simulations. The slope of the relation is a bit steeper in the case of FLAMINGO, fiducial and agrees very well in the fiducial case. The gas fraction obtained with our pipeline is a bit low at small masses with a slope that is slightly steeper than both simulation results. However, the curve remains within the 68 per cent contours at most masses. The power suppression agrees to 1-3 per cent, being slightly too high in the fiducial case while the fit is very good for the fgas-8$\sigma$ simulation. In both cases the suppression measured in FLAMINGO remains within the 68 per cent range of the model except for very small scales at $k\gtrsim 10$ $h$/Mpc.

In general, the agreement is slightly worse than for the baseline analysis presented in the main text, which is not surprising given that the model has no information about the halo distribution nor the satellite fraction. However, both the gas fraction and the power spectrum stay within the 68 per-cent prediction contours of the model, validating this alternative approach. 

\subsection{Results for the DESI samples}\label{app:freeHOD_desi}
Both approaches reproduce the measured mean halo masses to within 0.12~dex, or about $1\sigma$. For LRG-z3, LRG-z4 and BGS-11, they also distribute the galaxies similarly over haloes. LRG-z1 and LRG-z2 behave differently. With the HOD free, centrals in less massive haloes produce the low-mass end of the stellar-mass histograms. Much less satellites remain and the HOD parameters lie outside the published errors. Both approaches fit the kSZ profiles equally well. The stellar-to-halo mass relations agree above $M_{\rm h}\approx10^{13}\,\Msunh$ (see Fig.~\ref{fig:freeHOD_vs_constrainedHOD}).

Despite these differences, the gas parameters of the two approaches agree within $1\sigma$ for all samples, and so do the gas fractions and the power suppression (middle and bottom rows of Fig.~\ref{fig:freeHOD_vs_constrainedHOD}). The largest shift occurs for LRG-z1, where the free HOD gives slightly lower gas fractions and a stronger power suppression. With the free HOD, the suppression is also somewhat stronger for BGS-11 and weaker for LRG-z2, so that the increase of the suppression with redshift among the kSZ samples (Sect.~\ref{sec:results_z}) becomes less evident. The overall suppression nevertheless remains at least as strong as in FLAMINGO fgas-$8\sigma$ for all samples. We conclude that the gas fractions and the power suppression inferred from the kSZ profiles are robust to the treatment of the HOD within their uncertainties.

\section{Redshift evolution of bfc model parameters}\label{app:parameter_zevol}

In this appendix we investigate the redshift evolution of the individual gas and stellar parameters from the baryonification (bfc) model. We focus on the posteriors of both the kSZ and the X-ray analysis at different redshifts.

\begin{figure}
\centering
\includegraphics[width=0.99\textwidth]{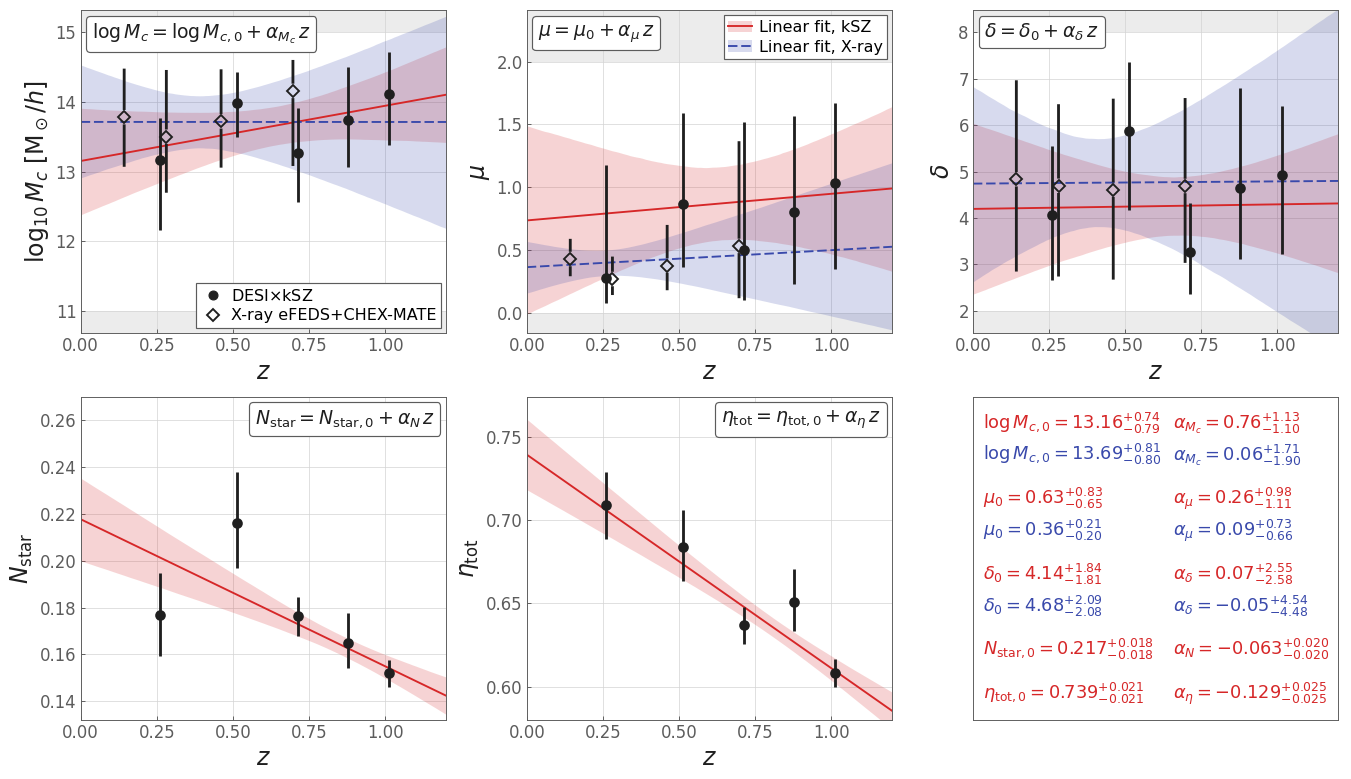}
\caption{\label{fig:param_zevol} Redshift evolution of the gas parameters (top) and stellar parameters (bottom) of the bfc model. Filled circles show the posterior medians and 68 per cent ranges from the stacked kSZ profiles, open diamonds those from the X-ray gas fractions. Lines with shaded bands are linear fits of Eq.~(\ref{eq:theta_z}) with their 68 per cent ranges (red for the kSZ profiles and blue for the X-ray gas fractions). Grey regions lie outside the flat prior ranges. The fitted values and errors are listed in the bottom-right panel.}
\end{figure}

Figure~\ref{fig:param_zevol} shows the marginalised posteriors (median and 68 per cent range) of the gas parameters $\log M_c$, $\mu$ and $\delta$ (top) and of the stellar parameters $N_{\rm star}$ and $\eta_{\rm tot}$ (bottom) as a function of redshift. The DESI$\times$kSZ and X-ray points are shown as filled and empty symbols. For the stellar parameters we only have measurements for the DESI$\times$kSZ case. We fit a linear relation
\begin{equation}\label{eq:theta_z}
\theta_{\rm bfc}(z) = \theta_{{\rm bfc},0} + \alpha_{\theta}\,z,
\end{equation}
to each data set, where $\theta_{\rm bfc}=\lbrace\log M_{\rm c},\mu,\delta,N_{\rm star},\eta_{\rm tot}\rbrace$ stands for a given bfc parameter. Each data point enters the likelihood as a two-sided Gaussian with widths given by the upper and lower halves of its 68 per cent range, and we assume flat priors on $\theta_{{\rm bfc},0}$ and $\alpha$. The resulting relations are shown as red and blue lines with 68 per cent bands. The resulting best fit values and errors on the redshift zero value $\theta_{\rm bfc,0}$ and the slope $\alpha_{\theta}$ are given in the sixth panel of Fig~\ref{fig:param_zevol}.

For all gas parameters, the slopes $\alpha_{\theta}$ are consistent with zero. The two probes also agree within their uncertainties. We conclude that there is no evidence for a substantial redshift evolution of the bfc gas parameters between $z\simeq0.1$ and $z\simeq1$. We note, however, that the individual constraints are broad and partly limited by the priors, so that a mild evolution cannot be excluded.

The stellar parameters, on the other hand, show a clear evolution. Both the normalisation and the high-mass slope of the stellar-to-halo mass relation decrease with redshift. This is not surprising, as the evolution of the stellar-to-halo mass relation has been pointed out by many previous studies \citep[e.g. Refs.][]{Moster:2012aaa, Behroozi:2012iw, Behroozi:2019kql}.

\bibliographystyle{JHEP}
\bibliography{bfc.bib}

@PREAMBLE{
 "\providecommand{\noopsort}[1]{}" 
 # "\providecommand{\singleletter}[1]{#1}%" 
}

@article{Bucko:2026eno,
    author = "Bucko, Jozef and others",
    title = "{Baryonification IV: Constraining baryonic feedback with X-ray gas fractions}",
    eprint = "2609.09144",
    archivePrefix = "arXiv",
    primaryClass = "astro-ph.CO",
    month = "9",
    year = "2026"
}

@article{Spergel:2015sza,
    author = "Spergel, D. and others",
    title = "{Wide-Field InfrarRed Survey Telescope-Astrophysics Focused Telescope Assets WFIRST-AFTA 2015 Report}",
    eprint = "1503.03757",
    archivePrefix = "arXiv",
    primaryClass = "astro-ph.IM",
    month = "3",
    year = "2015"
}

@article{Troster:2021gsz,
    author = {Tr{\"o}ster, Tilman and others},
    title = "{Joint constraints on cosmology and the impact of baryon feedback: Combining KiDS-1000 lensing with the thermal Sunyaev{\textendash}Zeldovich effect from Planck and ACT}",
    eprint = "2109.04458",
    archivePrefix = "arXiv",
    primaryClass = "astro-ph.CO",
    doi = "10.1051/0004-6361/202142197",
    journal = "Astron. Astrophys.",
    volume = "660",
    pages = "A27",
    year = "2022"
}

@article{Reischke:2025srr,
       author = {{Reischke}, Robert and {Hagstotz}, Steffen},
        title = "{A first measurement of baryonic feedback with Fast Radio Bursts}",
      journal = {\ojap},
         year = 2026,
        month = jun,
       volume = {9},
        pages = {64244},
          doi = {10.33232/001c.164244},
archivePrefix = {arXiv},
       eprint = {2507.17742},
 primaryClass = {astro-ph.CO},
       adsurl = {https://scixplorer.org/abs/2026OJAp....964244R}
}

@article{Sharma:2025lgt,
    author = "Sharma, Kritti and Krause, Elisabeth and Ravi, Vikram and Reischke, Robert and S., Pranjal R. and Connor, Liam",
    title = "{A Hydrodynamical Simulations-based Model that Connects the FRB DM{\textendash}Redshift Relation to Suppression of the Matter Power Spectrum via Feedback}",
    eprint = "2504.18745",
    archivePrefix = "arXiv",
    primaryClass = "astro-ph.CO",
    doi = "10.3847/1538-4357/adeca4",
    journal = "Astrophys. J.",
    volume = "989",
    number = "1",
    pages = "81",
    year = "2025"
}

@article{LeBrun:2013ywa,
    author = "Brun, Amandine M. C. Le and McCarthy, Ian G. and Schaye, Joop and Ponman, Trevor J.",
    title = "{Towards a realistic population of simulated galaxy groups and clusters}",
    eprint = "1312.5462",
    archivePrefix = "arXiv",
    primaryClass = "astro-ph.CO",
    doi = "10.1093/mnras/stu608",
    journal = "Mon. Not. Roy. Astron. Soc.",
    volume = "441",
    number = "2",
    pages = "1270--1290",
    year = "2014"
}

@article{Zheng:2004id,
    author = "Zheng, Zheng and Berlind, Andreas A. and Weinberg, David H. and Benson, Andrew J. and Baugh, Carlton M. and Cole, Shaun and Dave, Romeel and Frenk, Carlos S. and Katz, Neal and Lacey, Cedric G.",
    title = "{Theoretical models of the halo occupation distribution: Separating central and satellite galaxies}",
    eprint = "astro-ph/0408564",
    archivePrefix = "arXiv",
    doi = "10.1086/466510",
    journal = "Astrophys. J.",
    volume = "633",
    pages = "791--809",
    year = "2005"
}

@article{Kravtsov:2014sra,
    author = "Kravtsov, Andrey and Vikhlinin, Alexey and Meshscheryakov, Alexander",
    title = "{Stellar mass -- halo mass relation and star formation efficiency in high-mass halos}",
    eprint = "1401.7329",
    archivePrefix = "arXiv",
    primaryClass = "astro-ph.CO",
    doi = "10.1134/S1063773717120015",
    journal = "Astron. Lett.",
    volume = "44",
    number = "1",
    pages = "8--34",
    year = "2018"
}

@article{Nagai:2004ac,
    author = "Nagai, Daisuke and Kravtsov, Andrey V.",
    title = "{The radial distribution of galaxies in lcdm clusters}",
    eprint = "astro-ph/0408273",
    archivePrefix = "arXiv",
    doi = "10.1086/426016",
    journal = "Astrophys. J.",
    volume = "618",
    pages = "557--568",
    year = "2005"
}

@article{Budzynski:2012yd,
    author = "Budzynski, J. M. and Koposov, S. and McCarthy, I. G. and McGee, S. L. and Belokurov, V.",
    title = "{The radial distribution of galaxies in groups and clusters}",
    eprint = "1201.5491",
    archivePrefix = "arXiv",
    primaryClass = "astro-ph.CO",
    doi = "10.1111/j.1365-2966.2012.20663.x",
    journal = "Mon. Not. Roy. Astron. Soc.",
    volume = "423",
    pages = "104",
    year = "2012"
}

@article{Brunner:2021hto,
    author = "Brunner, H. and others",
    title = "{The eROSITA Final Equatorial Depth Survey (eFEDS) - X-ray catalogue}",
    eprint = "2106.14517",
    archivePrefix = "arXiv",
    primaryClass = "astro-ph.HE",
    doi = "10.1051/0004-6361/202141266",
    journal = "Astron. Astrophys.",
    volume = "661",
    pages = "A1",
    year = "2022"
}

@article{Chiu:2021wst,
    author = "Chiu, I-Non and others",
    title = "{The eROSITA Final Equatorial-Depth Survey (eFEDS) - X-ray observable-to-mass-and-redshift relations of galaxy clusters and groups with weak-lensing mass calibration from the Hyper Suprime-Cam Subaru Strategic Program survey}",
    eprint = "2107.05652",
    archivePrefix = "arXiv",
    primaryClass = "astro-ph.CO",
    doi = "10.1051/0004-6361/202141755",
    journal = "Astron. Astrophys.",
    volume = "661",
    pages = "A11",
    year = "2022"
}

@article{Bahar:2021hpi,
    author = "Bahar, Y. Emre and others",
    title = "{The eROSITA Final Equatorial-Depth Survey (eFEDS) - X-ray properties and scaling relations of galaxy clusters and groups}",
    eprint = "2110.09534",
    archivePrefix = "arXiv",
    primaryClass = "astro-ph.CO",
    doi = "10.1051/0004-6361/202142462",
    journal = "Astron. Astrophys.",
    volume = "661",
    pages = "A7",
    year = "2022"
}

@article{Gonzalez:2013awy,
    author = "Gonzalez, Anthony H. and Sivanandam, Suresh and Zabludoff, Ann I. and Zaritsky, Dennis",
    title = "{Galaxy Cluster Baryon Fractions Revisited}",
    eprint = "1309.3565",
    archivePrefix = "arXiv",
    primaryClass = "astro-ph.CO",
    doi = "10.1088/0004-637X/778/1/14",
    journal = "Astrophys. J.",
    volume = "778",
    pages = "14",
    year = "2013"
}

@article{DES:2017pjh,
    author = "Chiu, I. and others",
    collaboration = "DES, SPT",
    title = "{Baryon Content in a Sample of 91 Galaxy Clusters Selected by the South Pole Telescope at 0.2 {\ensuremath{<}} z {\ensuremath{<}} 1.25}",
    eprint = "1711.00917",
    archivePrefix = "arXiv",
    primaryClass = "astro-ph.CO",
    reportNumber = "FERMILAB-PUB-17-442-AE",
    doi = "10.1093/mnras/sty1284",
    journal = "Mon. Not. Roy. Astron. Soc.",
    volume = "478",
    number = "3",
    pages = "3072--3099",
    year = "2018"
}

@article{Kovac:2025aaa,
    author = "Kova{\v{c}}, Michael and Nicola, Andrina and Bucko, Jozef and Schneider, Aurel and Reischke, Robert and Giri, Sambit K. and Teyssier, Romain and Schaller, Matthieu and Schaye, Joop",
    title = "{Baryonification II: constraining feedback with X-ray and kinematic Sunyaev-Zel'dovich observations}",
    eprint = "2507.07991",
    archivePrefix = "arXiv",
    primaryClass = "astro-ph.CO",
    doi = "10.1088/1475-7516/2025/11/046",
    journal = "JCAP",
    volume = "11",
    pages = "046",
    year = "2025"
}

@article{Garcia-Garcia:2024gzy,
    author = "Garc{\'\i}a-Garc{\'\i}a, Carlos and Zennaro, Matteo and Aric{\`o}, Giovanni and Alonso, David and Angulo, Raul E.",
    title = "{Cosmic shear with small scales: DES-Y3, KiDS-1000 and HSC-DR1}",
    eprint = "2403.13794",
    archivePrefix = "arXiv",
    primaryClass = "astro-ph.CO",
    doi = "10.1088/1475-7516/2024/08/024",
    journal = "JCAP",
    volume = "08",
    pages = "024",
    year = "2024"
}

@article{Siegel:2025ivd,
    author = "Siegel, Jared and Bigwood, Leah and Amon, Alexandra and McCullough, Jamie and Yamamoto, Masaya and McCarthy, Ian G. and Schaller, Matthieu and Schaye, Joop and Schneider, Aurel",
    title = "{The suppression of the matter power spectrum: strong feedback from X-ray gas mass fractions, kSZ effect profiles, and galaxy{\textendash}galaxy lensing}",
    eprint = "2512.02954",
    archivePrefix = "arXiv",
    primaryClass = "astro-ph.CO",
    doi = "10.1093/mnras/stag993",
    journal = "Mon. Not. Roy. Astron. Soc.",
    volume = "549",
    number = "4",
    pages = "stag993",
    year = "2026"
}

@article{Guachalla:2023lbx,
    author = "Guachalla, Bernardita Ried and Schaan, Emmanuel and Hadzhiyska, Boryana and Ferraro, Simone",
    title = "{Velocity reconstruction in the era of DESI and Rubin/LSST. I. Exploring spectroscopic, photometric, and hybrid samples}",
    eprint = "2312.12435",
    archivePrefix = "arXiv",
    primaryClass = "astro-ph.CO",
    doi = "10.1103/PhysRevD.109.103533",
    journal = "Phys. Rev. D",
    volume = "109",
    number = "10",
    pages = "103533",
    year = "2024"
}

@article{Amodeo:2020mmu,
    author = "Amodeo, Stefania and others",
    title = "{Atacama Cosmology Telescope: Modeling the gas thermodynamics in BOSS CMASS galaxies from kinematic and thermal Sunyaev-Zel{\textquoteright}dovich measurements}",
    eprint = "2009.05558",
    archivePrefix = "arXiv",
    primaryClass = "astro-ph.CO",
    doi = "10.1103/PhysRevD.103.063514",
    journal = "Phys. Rev. D",
    volume = "103",
    number = "6",
    pages = "063514",
    year = "2021",
    note = "[Erratum: Phys.Rev.D 107, 063514 (2023)]"
}

@article{Huang_2019,
   title={Weak lensing reveals a tight connection between dark matter halo mass and the distribution of stellar mass in massive galaxies},
   volume={492},
   ISSN={1365-2966},
   url={http://dx.doi.org/10.1093/mnras/stz3314},
   DOI={10.1093/mnras/stz3314},
   number={3},
   journal={Monthly Notices of the Royal Astronomical Society},
   publisher={Oxford University Press (OUP)},
   author={Huang, Song and Leauthaud, Alexie and Hearin, Andrew and Behroozi, Peter and Bradshaw, Christopher and Ardila, Felipe and Speagle, Joshua and Tenneti, Ananth and Bundy, Kevin and Greene, Jenny and Sifón, Cristóbal and Bahcall, Neta},
   year={2019},
   month=Dec, pages={3685–3707} }

@article{Ondaro-Mallea:2026kqb,
    author = "Ondaro-Mallea, Lurdes and Hadzhiyska, Boryana and Angulo, Raul E.",
    title = "{Interpreting the stacked kinetic SZ signal II: the degeneracy between satellite galaxies and baryonic feedback}",
    eprint = "2610.17200",
    archivePrefix = "arXiv",
    primaryClass = "astro-ph.CO",
    month = "10",
    year = "2026"
}

@article{Liu:2026bsb,
    author = "Liu, R. Henry and others",
    title = "{Model-Independent Measurement of Baryon Gas Fractions through Galaxy-Galaxy Lensing and the Kinematic Sunyaev-Zel'dovich Effect}",
    eprint = "2609.22466",
    archivePrefix = "arXiv",
    primaryClass = "astro-ph.CO",
    reportNumber = "FERMILAB-PUB-26-0731-PPD",
    month = "9",
    year = "2026"
}

@article{Liu:2021ewv,
    author = "Liu, A. and others",
    title = "{The eROSITA Final Equatorial-Depth Survey (eFEDS) - Catalog of galaxy clusters and groups}",
    eprint = "2106.14518",
    archivePrefix = "arXiv",
    primaryClass = "astro-ph.CO",
    doi = "10.1051/0004-6361/202141120",
    journal = "Astron. Astrophys.",
    volume = "661",
    pages = "A2",
    year = "2022"
}

@article{CHEX-MATE:2020bie,
    author = "Arnaud, M. and others",
    collaboration = "CHEX-MATE",
    title = "{The Cluster HEritage project with XMM-Newton: Mass Assembly and Thermodynamics at the Endpoint of structure formation - I. Programme overview}",
    eprint = "2010.11972",
    archivePrefix = "arXiv",
    primaryClass = "astro-ph.CO",
    doi = "10.1051/0004-6361/202039632",
    journal = "Astron. Astrophys.",
    volume = "650",
    pages = "A104",
    year = "2021"
}

@article{AtacamaCosmologyTelescope:2025vnj,
    author = "Naess, Sigurd and others",
    collaboration = "Atacama Cosmology Telescope",
    title = "{The Atacama Cosmology Telescope: DR6 maps}",
    eprint = "2503.14451",
    archivePrefix = "arXiv",
    primaryClass = "astro-ph.CO",
    reportNumber = "FERMILAB-PUB-25-0160-PPD",
    doi = "10.1088/1475-7516/2025/11/061",
    journal = "JCAP",
    volume = "11",
    pages = "061",
    year = "2025"
}

@article{Mead:2020vgs,
    author = {Mead, Alexander and Brieden, Samuel and Tr{\"o}ster, Tilman and Heymans, Catherine},
    title = "{hmcode-2020: improved modelling of non-linear cosmological power spectra with baryonic feedback}",
    eprint = "2009.01858",
    archivePrefix = "arXiv",
    primaryClass = "astro-ph.CO",
    doi = "10.1093/mnras/stab082",
    journal = "Mon. Not. Roy. Astron. Soc.",
    volume = "502",
    number = "1",
    pages = "1401--1422",
    year = "2021"
}

@article{Eckert:2025pcf,
    author = "Eckert, D. and others",
    title = "{The impact of strong feedback on galaxy group scaling relations}",
    eprint = "2512.04203",
    archivePrefix = "arXiv",
    primaryClass = "astro-ph.CO",
    doi = "10.1051/0004-6361/202558334",
    journal = "Astron. Astrophys.",
    volume = "709",
    pages = "L4",
    year = "2026"
}

@article{Xu:2023qmp,
    author = "Xu, Jiachuan and Eifler, Tim and Miranda, Vivian and Fang, Xiao and Saraivanov, Evan and Krause, Elisabeth and Huang, Hung-Jin and Benabed, Karim and Zhong, Kunhao",
    title = "{Constraining baryonic physics with DES Y1 and Planck data: Combining galaxy clustering, weak lensing, and CMB lensing}",
    eprint = "2311.08047",
    archivePrefix = "arXiv",
    primaryClass = "astro-ph.CO",
    doi = "10.1103/PhysRevD.110.063532",
    journal = "Phys. Rev. D",
    volume = "110",
    number = "6",
    pages = "063532",
    year = "2024"
}

@article{DES:2020rmk,
    author = "Huang, Hung-Jin and others",
    collaboration = "DES",
    title = "{Dark energy survey year 1 results: Constraining baryonic physics in the Universe}",
    eprint = "2007.15026",
    archivePrefix = "arXiv",
    primaryClass = "astro-ph.CO",
    reportNumber = "DES-2020-0557, FERMILAB-PUB-20-286-AE",
    doi = "10.1093/mnras/stab357",
    journal = "Mon. Not. Roy. Astron. Soc.",
    volume = "502",
    number = "4",
    pages = "6010--6031",
    year = "2021"
}

@article{Medlock:2025utc,
    author = "Medlock, Isabel and Nagai, Daisuke and Alc{\'a}zar, Daniel Angl{\'e}s and Gebhardt, Matthew",
    title = "{Constraining Baryonic Feedback Effects on the Matter Power Spectrum with Fast Radio Bursts}",
    eprint = "2501.17922",
    archivePrefix = "arXiv",
    primaryClass = "astro-ph.CO",
    doi = "10.3847/1538-4357/adbc9c",
    journal = "Astrophys. J.",
    volume = "983",
    number = "1",
    pages = "46",
    year = "2025"
}

@article{DarkEnergySurvey:2025btd,
    author = "Pandey, S. and others",
    collaboration = "Dark Energy Survey, Atacama Cosmology Telescope",
    title = "{Constraints on cosmology and baryonic feedback with a joint analysis of Dark Energy Survey Year 3 lensing data and ACT DR6 thermal Sunyaev-Zel{\textquoteright}dovich effect observations}",
    eprint = "2506.07432",
    archivePrefix = "arXiv",
    primaryClass = "astro-ph.CO",
    reportNumber = "FERMILAB-PUB-25-0394-PPD",
    doi = "10.1103/zbwq-mjq5",
    journal = "Phys. Rev. D",
    volume = "114",
    number = "12",
    pages = "123516",
    year = "2026"
}

@article{DES:2021sgf,
    author = "Pandey, S. and others",
    collaboration = "DES, ACT",
    title = "{Cross-correlation of Dark Energy Survey Year 3 lensing data with ACT and Planck thermal Sunyaev-Zel{\textquoteright}dovich effect observations. II. Modeling and constraints on halo pressure profiles}",
    eprint = "2108.01601",
    archivePrefix = "arXiv",
    primaryClass = "astro-ph.CO",
    reportNumber = "DES-2021-0636, FERMILAB-PUB-21-331-AE",
    doi = "10.1103/PhysRevD.105.123526",
    journal = "Phys. Rev. D",
    volume = "105",
    number = "12",
    pages = "123526",
    year = "2022"
}

@article{Siegel:2025frt,
    author = "Siegel, Jared C. and Amon, Alexandra and McCarthy, Ian G. and Bigwood, Leah and Yamamoto, Masaya and Bulbul, Esra and Greene, Jenny E. and McCullough, Jamie and Schaller, Matthieu and Schaye, Joop",
    title = "{Joint X-Ray, Kinetic Sunyaev{\textendash}Zeldovich, and Weak Lensing Measurements: Toward a Consensus Picture of Efficient Gas Expulsion from Groups and Clusters}",
    eprint = "2509.10455",
    archivePrefix = "arXiv",
    primaryClass = "astro-ph.CO",
    doi = "10.3847/1538-4357/ae5dc2",
    journal = "Astrophys. J.",
    volume = "1003",
    number = "2",
    pages = "151",
    year = "2026"
}

@article{Popesso:2024ref,
    author = "Popesso, P. and others",
    title = "{The hot gas mass fraction in halos - From Milky Way-like groups to massive clusters}",
    eprint = "2411.16555",
    archivePrefix = "arXiv",
    primaryClass = "astro-ph.GA",
    doi = "10.1051/0004-6361/202453256",
    journal = "Astron. Astrophys.",
    volume = "707",
    pages = "A362",
    year = "2026"
}

@article{Amon:2022azi,
    author = "Amon, Alexandra and Efstathiou, George",
    title = "{A non-linear solution to the $S_8$ tension?}",
    eprint = "2206.11794",
    archivePrefix = "arXiv",
    primaryClass = "astro-ph.CO",
    doi = "10.1093/mnras/stac2429",
    journal = "Mon. Not. Roy. Astron. Soc.",
    volume = "516",
    number = "4",
    pages = "5355--5366",
    year = "2022"
}

@article{Semboloni:2011fe,
    author = "Semboloni, Elisabetta and Hoekstra, Henk and Schaye, Joop and van Daalen, Marcel P. and McCarthy, Ian J.",
    title = "{Quantifying the effect of baryon physics on weak lensing tomography}",
    eprint = "1105.1075",
    archivePrefix = "arXiv",
    primaryClass = "astro-ph.CO",
    doi = "10.1111/j.1365-2966.2011.19385.x",
    journal = "Mon. Not. Roy. Astron. Soc.",
    volume = "417",
    pages = "2020",
    year = "2011"
}

@article{Dalal:2023olq,
    author = "Dalal, Roohi and others",
    title = "{Hyper Suprime-Cam Year 3 results: Cosmology from cosmic shear power spectra}",
    eprint = "2304.00701",
    archivePrefix = "arXiv",
    primaryClass = "astro-ph.CO",
    doi = "10.1103/PhysRevD.108.123519",
    journal = "Phys. Rev. D",
    volume = "108",
    number = "12",
    pages = "123519",
    year = "2023"
}

@article{Li:2023tui,
    author = "Li, Xiangchong and others",
    title = "{Hyper Suprime-Cam Year 3 results: Cosmology from cosmic shear two-point correlation functions}",
    eprint = "2304.00702",
    archivePrefix = "arXiv",
    primaryClass = "astro-ph.CO",
    doi = "10.1103/PhysRevD.108.123518",
    journal = "Phys. Rev. D",
    volume = "108",
    number = "12",
    pages = "123518",
    year = "2023"
}

@article{DES:2021vln,
    author = "Secco, L. F. and others",
    collaboration = "DES",
    title = "{Dark Energy Survey Year 3 results: Cosmology from cosmic shear and robustness to modeling uncertainty}",
    eprint = "2105.13544",
    archivePrefix = "arXiv",
    primaryClass = "astro-ph.CO",
    reportNumber = "FERMILAB-PUB-21-253-AE, DES-2019-0480",
    doi = "10.1103/PhysRevD.105.023515",
    journal = "Phys. Rev. D",
    volume = "105",
    number = "2",
    pages = "023515",
    year = "2022"
}

@article{Yang:2008eg,
    author = "Yang, Xiaohu and Mo, H. J. and Bosch, Frank C. van den",
    title = "{Galaxy Groups in the SDSS DR4: III. the luminosity and stellar mass functions}",
    eprint = "0808.0539",
    archivePrefix = "arXiv",
    primaryClass = "astro-ph",
    doi = "10.1088/0004-637X/695/2/900",
    journal = "Astrophys. J.",
    volume = "695",
    pages = "900--916",
    year = "2009"
}

@article{Tinker:2008ff,
    author = "Tinker, Jeremy L. and Kravtsov, Andrey V. and Klypin, Anatoly and Abazajian, Kevork and Warren, Michael S. and Yepes, Gustavo and Gottlober, Stefan and Holz, Daniel E.",
    title = "{Toward a halo mass function for precision cosmology: The Limits of universality}",
    eprint = "0803.2706",
    archivePrefix = "arXiv",
    primaryClass = "astro-ph",
    doi = "10.1086/591439",
    journal = "Astrophys. J.",
    volume = "688",
    pages = "709--728",
    year = "2008"
}

@article{Hadzhiyska:2026uyq,
    author = "Hadzhiyska, B. and others",
    title = "{Precision Kinematic Sunyaev--Zel'dovich Measurements Across Halo Mass and Redshift with DESI DR2 and ACT DR6: Part II. Bright Galaxy Survey and Emission-Line Galaxies}",
    eprint = "2604.19745",
    archivePrefix = "arXiv",
    primaryClass = "astro-ph.CO",
    reportNumber = "FERMILAB-PUB-26-0279-PPD",
    doi = "10.5281/zenodo.19160138",
    month = "4",
    year = "2026"
}

@article{Qu:2026zyh,
    author = "Qu, F. J. and others",
    title = "{Precision Kinematic Sunyaev--Zel'dovich Measurements Across Halo Mass and Redshift with DESI DR2 and ACT DR6: Part I. Luminous Red Galaxies}",
    eprint = "2604.19744",
    archivePrefix = "arXiv",
    primaryClass = "astro-ph.CO",
    reportNumber = "FERMILAB-PUB-26-0280-PPD",
    doi = "10.5281/zenodo.18334134",
    month = "4",
    year = "2026"
}

@article{Schneider:2025zca,
    author = "Schneider, Aurel and others",
    title = "{Baryonification: an alternative to hydrodynamical simulations for cosmological studies}",
    eprint = "2507.07892",
    archivePrefix = "arXiv",
    primaryClass = "astro-ph.CO",
    doi = "10.1088/1475-7516/2025/12/043",
    journal = "JCAP",
    volume = "12",
    pages = "043",
    year = "2025"
}

@article{vanDaalen:2019pst,
    author = "van Daalen, Marcel P. and McCarthy, Ian G. and Schaye, Joop",
    title = "{Exploring the effects of galaxy formation on matter clustering through a library of simulation power spectra}",
    eprint = "1906.00968",
    archivePrefix = "arXiv",
    primaryClass = "astro-ph.CO",
    doi = "10.1093/mnras/stz3199",
    journal = "Mon. Not. Roy. Astron. Soc.",
    volume = "491",
    number = "2",
    pages = "2424--2446",
    year = "2020"
}

@article{Chisari:2018prw,
    author = "Chisari, Nora Elisa and Richardson, Mark L. A. and Devriendt, Julien and Dubois, Yohan and Schneider, Aurel and Brun, M. C., Amandine Le and Beckmann, Ricarda S. and Peirani, Sebastien and Slyz, Adrianne and Pichon, Christophe",
    title = "{The impact of baryons on the matter power spectrum from the Horizon-AGN cosmological hydrodynamical simulation}",
    eprint = "1801.08559",
    archivePrefix = "arXiv",
    primaryClass = "astro-ph.CO",
    doi = "10.1093/mnras/sty2093",
    journal = "Mon. Not. Roy. Astron. Soc.",
    volume = "480",
    number = "3",
    pages = "3962--3977",
    year = "2018"
}

@article{DESI:2022xcl,
    author = "Abareshi, B. and others",
    collaboration = "DESI",
    title = "{Overview of the Instrumentation for the Dark Energy Spectroscopic Instrument}",
    eprint = "2205.10939",
    archivePrefix = "arXiv",
    primaryClass = "astro-ph.IM",
    doi = "10.3847/1538-3881/ac882b",
    journal = "Astron. J.",
    volume = "164",
    number = "5",
    pages = "207",
    year = "2022"
}

@article{DESI:2025zgx,
    author = "Abdul Karim, M. and others",
    collaboration = "DESI",
    title = "{DESI DR2 results. II. Measurements of baryon acoustic oscillations and cosmological constraints}",
    eprint = "2503.14738",
    archivePrefix = "arXiv",
    primaryClass = "astro-ph.CO",
    reportNumber = "FERMILAB-PUB-25-0169-PPD",
    doi = "10.1103/tr6y-kpc6",
    journal = "Phys. Rev. D",
    volume = "112",
    number = "8",
    pages = "083515",
    year = "2025"
}

@article{Hahn:2022dnf,
    author = "Hahn, ChangHoon and others",
    title = "{The DESI Bright Galaxy Survey: Final Target Selection, Design, and Validation}",
    eprint = "2208.08512",
    archivePrefix = "arXiv",
    primaryClass = "astro-ph.CO",
    doi = "10.3847/1538-3881/accff8",
    journal = "Astron. J.",
    volume = "165",
    number = "6",
    pages = "253",
    year = "2023"
}

@article{DESI:2022gle,
    author = "Zhou, Rongpu and others",
    collaboration = "DESI",
    title = "{Target Selection and Validation of DESI Luminous Red Galaxies}",
    eprint = "2208.08515",
    archivePrefix = "arXiv",
    primaryClass = "astro-ph.CO",
    doi = "10.3847/1538-3881/aca5fb",
    journal = "Astron. J.",
    volume = "165",
    number = "2",
    pages = "58",
    year = "2023"
}

@article{eROSITA:2020emt,
    author = "Predehl, P. and others",
    collaboration = "eROSITA",
    title = "{The eROSITA X-ray telescope on SRG}",
    eprint = "2010.03477",
    archivePrefix = "arXiv",
    primaryClass = "astro-ph.HE",
    doi = "10.1051/0004-6361/202039313",
    journal = "Astron. Astrophys.",
    volume = "647",
    pages = "A1",
    year = "2021"
}

@article{XMM:2001haf,
    author = "Jansen, F. and others",
    collaboration = "XMM",
    title = "{XMM-Newton observatory. I. The spacecraft and operations.}",
    doi = "10.1051/0004-6361:20000036",
    journal = "Astron. Astrophys.",
    volume = "365",
    pages = "L1--L6",
    year = "2001"
}

@article{SimonsObservatory:2018koc,
    author = "Ade, Peter and others",
    collaboration = "Simons Observatory",
    title = "{The Simons Observatory: Science goals and forecasts}",
    eprint = "1808.07445",
    archivePrefix = "arXiv",
    primaryClass = "astro-ph.CO",
    doi = "10.1088/1475-7516/2019/02/056",
    journal = "JCAP",
    volume = "02",
    pages = "056",
    year = "2019"
}

@article{eROSITA:2024oyj,
    author = "Merloni, A. and others",
    collaboration = "eROSITA",
    title = "{The SRG/eROSITA all-sky survey - First X-ray catalogues and data release of the western Galactic hemisphere}",
    eprint = "2401.17274",
    archivePrefix = "arXiv",
    primaryClass = "astro-ph.HE",
    doi = "10.1051/0004-6361/202347165",
    journal = "Astron. Astrophys.",
    volume = "682",
    pages = "A34",
    year = "2024"
}

@article{Obuljen:2018kdy,
    author = "Obuljen, Andrej and Alonso, David and Villaescusa-Navarro, Francisco and Yoon, Ilsang and Jones, Michael",
    title = "{The H I content of dark matter haloes at z {\ensuremath{\approx}} 0 from ALFALFA}",
    eprint = "1805.00934",
    archivePrefix = "arXiv",
    primaryClass = "astro-ph.CO",
    doi = "10.1093/mnras/stz1118",
    journal = "Mon. Not. Roy. Astron. Soc.",
    volume = "486",
    number = "4",
    pages = "5124--5138",
    year = "2019"
}

@article{Guo:2020stack,
    author = "Guo, Hong and Jones, Michael G. and Haynes, Martha P. and Fu, Jian",
    title = "{Direct Measurement of the HI-Halo Mass Relation through Stacking}",
    eprint = "2004.04762",
    archivePrefix = "arXiv",
    primaryClass = "astro-ph.GA",
    doi = "10.3847/1538-4357/ab886f",
    journal = "Astrophys. J.",
    volume = "894",
    pages = "92",
    year = "2020"
}

@article{Villaescusa-Navarro:2018vsg,
    author = "Villaescusa-Navarro, Francisco and others",
    title = "{Ingredients for 21 cm Intensity Mapping}",
    eprint = "1804.09180",
    archivePrefix = "arXiv",
    primaryClass = "astro-ph.CO",
    doi = "10.3847/1538-4357/aadba0",
    journal = "Astrophys. J.",
    volume = "866",
    number = "2",
    pages = "135",
    year = "2018"
}

@article{Ondaro-Mallea:2026gkv,
    author = "Ondaro-Mallea, Lurdes and Angulo, Raul E. and Hadzhiyska, Boryana and Schaye, Joop",
    title = "{Interpreting the stacked kinetic SZ effect I: velocity reconstruction and non-linear velocity effects}",
    eprint = "2607.23339",
    archivePrefix = "arXiv",
    primaryClass = "astro-ph.CO",
    month = "7",
    year = "2026"
}

@article{Schneider:2019snl,
    author = "Schneider, Aurel and Stoira, Nicola and Refregier, Alexandre and Weiss, Andreas J. and Knabenhans, Mischa and Stadel, Joachim and Teyssier, Romain",
    title = "{Baryonic effects for weak lensing. Part I. Power spectrum and covariance matrix}",
    eprint = "1910.11357",
    archivePrefix = "arXiv",
    primaryClass = "astro-ph.CO",
    doi = "10.1088/1475-7516/2020/04/019",
    journal = "JCAP",
    volume = "04",
    pages = "019",
    year = "2020"
}

@article{Schneider:2019xpf,
    author = "Schneider, Aurel and Refregier, Alexandre and Grandis, Sebastian and Eckert, Dominique and Stoira, Nicola and Kacprzak, Tomasz and Knabenhans, Mischa and Stadel, Joachim and Teyssier, Romain",
    title = "{Baryonic effects for weak lensing. Part II. Combination with X-ray data and extended cosmologies}",
    eprint = "1911.08494",
    archivePrefix = "arXiv",
    primaryClass = "astro-ph.CO",
    doi = "10.1088/1475-7516/2020/04/020",
    journal = "JCAP",
    volume = "04",
    pages = "020",
    year = "2020"
}

@article{vanDaalen:2011xb,
    author = "van Daalen, Marcel P. and Schaye, Joop and Booth, C. M. and Vecchia, Claudio Dalla",
    title = "{The effects of galaxy formation on the matter power spectrum: A challenge for precision cosmology}",
    eprint = "1104.1174",
    archivePrefix = "arXiv",
    primaryClass = "astro-ph.CO",
    doi = "10.1111/j.1365-2966.2011.18981.x",
    journal = "Mon. Not. Roy. Astron. Soc.",
    volume = "415",
    pages = "3649--3665",
    year = "2011"
}

@article{Schaller:2024jiq,
       author = {{Schaller}, Matthieu and {Schaye}, Joop and {Kugel}, Roi and {Broxterman}, Jeger C. and {van Daalen}, Marcel P.},
        title = "{The FLAMINGO project: baryon effects on the matter power spectrum}",
      journal = {\mnras},
         year = 2025,
        month = may,
       volume = {539},
       number = {2},
        pages = {1337-1351},
          doi = {10.1093/mnras/staf569},
archivePrefix = {arXiv},
       eprint = {2410.17109},
 primaryClass = {astro-ph.CO},
       adsurl = {https://ui.adsabs.harvard.edu/abs/2025MNRAS.539.1337S}
}

@article{McCarthy:2016mry,
    author = "McCarthy, Ian G. and Schaye, Joop and Bird, Simeon and Le Brun, Amandine M. C.",
    title = "{The BAHAMAS project: Calibrated hydrodynamical simulations for large-scale structure cosmology}",
    eprint = "1603.02702",
    archivePrefix = "arXiv",
    primaryClass = "astro-ph.CO",
    doi = "10.1093/mnras/stw2792",
    journal = "Mon. Not. Roy. Astron. Soc.",
    volume = "465",
    number = "3",
    pages = "2936--2965",
    year = "2017"
}

@ARTICLE{2026arXiv260114559D,
       author = {{DES Collaboration} and {Abbott}, T.~M.~C. and {Adamow}, M. and {Aguena}, M. and {Alarcon}, A. and {Allam}, S.~S. and {Alves}, O. and {Amon}, A. and {Anbajagane}, D. and {Andrade-Oliveira}, F. and et al.},
        title = "{Dark Energy Survey Year 6 Results: Cosmological Constraints from Galaxy Clustering and Weak Lensing}",
      journal = {arXiv e-prints},
         year = 2026,
        month = jan,
          eid = {arXiv:2601.14559},
        pages = {arXiv:2601.14559},
          doi = {10.48550/arXiv.2601.14559},
archivePrefix = {arXiv},
       eprint = {2601.14559},
 primaryClass = {astro-ph.CO},
       adsurl = {https://scixplorer.org/abs/2026arXiv260114559D}
}

@article{Wright:2025xka,
       author = {{Wright}, Angus H. and {St{\"o}lzner}, Benjamin and {Asgari}, Marika and {Bilicki}, Maciej and {Giblin}, Benjamin and {Heymans}, Catherine and {Hildebrandt}, Hendrik and {Hoekstra}, Henk and {Joachimi}, Benjamin and {Kuijken}, Konrad and et al.},
        title = "{KiDS-Legacy: Cosmological constraints from cosmic shear with the complete Kilo-Degree Survey}",
      journal = {\aap},
         year = 2025,
        month = nov,
       volume = {703},
          eid = {A158},
        pages = {A158},
          doi = {10.1051/0004-6361/202554908},
archivePrefix = {arXiv},
       eprint = {2503.19441},
 primaryClass = {astro-ph.CO},
       adsurl = {https://scixplorer.org/abs/2025A&A...703A.158W}
}

@article{DES:2024iny,
    author = "Bigwood, L. and others",
    collaboration = "DES",
    title = "{Weak lensing combined with the kinetic Sunyaev\textendash{}Zel\textquoteright{}dovich effect: a study of baryonic feedback}",
    eprint = "2404.06098",
    archivePrefix = "arXiv",
    primaryClass = "astro-ph.CO",
    reportNumber = "DES-2024-0827, FERMILAB-PUB-24-0130-PPD",
    doi = "10.1093/mnras/stae2100",
    journal = "Mon. Not. Roy. Astron. Soc.",
    volume = "534",
    number = "1",
    pages = "655--682",
    year = "2024"
}

@article{Grandis:2023qwx,
    author = "Grandis, Sebastian and Arico', Giovanni and Schneider, Aurel and Linke, Laila",
    title = "{Determining the baryon impact on the matter power spectrum with galaxy clusters}",
    eprint = "2309.02920",
    archivePrefix = "arXiv",
    primaryClass = "astro-ph.CO",
    doi = "10.1093/mnras/stae259",
    journal = "Mon. Not. Roy. Astron. Soc.",
    volume = "528",
    number = "3",
    pages = "4379--4392",
    year = "2024"
}

@article{Moster:2012aaa,
      author = {{Moster}, Benjamin P. and {Naab}, Thorsten and {White}, Simon D.~M.},
        title = "{Galactic star formation and accretion histories from matching galaxies to dark matter haloes}",
      journal = {\mnras},
         year = 2013,
        month = feb,
       volume = {428},
       number = {4},
        pages = {3121-3138},
          doi = {10.1093/mnras/sts261},
archivePrefix = {arXiv},
       eprint = {1205.5807},
 primaryClass = {astro-ph.CO},
       adsurl = {https://ui.adsabs.harvard.edu/abs/2013MNRAS.428.3121M}
}

@article{Chisari:2019tus,
    author = "Chisari, Nora Elisa and others",
    title = "{Modelling baryonic feedback for survey cosmology}",
    eprint = "1905.06082",
    archivePrefix = "arXiv",
    primaryClass = "astro-ph.CO",
    doi = "10.21105/astro.1905.06082",
    journal = "Open J. Astrophys.",
    volume = "2",
    number = "1",
    pages = "4",
    year = "2019"
}

@article{DES:2022eua,
    author = "Chen, A. and others",
    collaboration = "DES",
    title = "{Constraining the baryonic feedback with cosmic shear using the DES Year-3 small-scale measurements}",
    eprint = "2206.08591",
    archivePrefix = "arXiv",
    primaryClass = "astro-ph.CO",
    reportNumber = "FERMILAB-PUB-22-540-AD-PPD-SCD-V",
    doi = "10.1093/mnras/stac3213",
    journal = "Mon. Not. Roy. Astron. Soc.",
    volume = "518",
    number = "4",
    pages = "5340--5355",
    year = "2023"
}

@article{Arico:2023ocu,
    author = "Aric\`o, Giovanni and Angulo, Raul E. and Zennaro, Matteo and Contreras, Sergio and Chen, Angela and Hern\'andez-Monteagudo, Carlos",
    title = "{DES Y3 cosmic shear down to small scales: Constraints on cosmology and baryons}",
    eprint = "2303.05537",
    archivePrefix = "arXiv",
    primaryClass = "astro-ph.CO",
    doi = "10.1051/0004-6361/202346539",
    journal = "Astron. Astrophys.",
    volume = "678",
    pages = "A109",
    year = "2023"
}

@article{Schneider:2021wds,
    author = "Schneider, Aurel and Giri, Sambit K. and Amodeo, Stefania and Refregier, Alexandre",
    title = "{Constraining baryonic feedback and cosmology with weak-lensing, X-ray, and kinematic Sunyaev\textendash{}Zeldovich observations}",
    eprint = "2110.02228",
    archivePrefix = "arXiv",
    primaryClass = "astro-ph.CO",
    doi = "10.1093/mnras/stac1493",
    journal = "Mon. Not. Roy. Astron. Soc.",
    volume = "514",
    number = "3",
    pages = "3802--3814",
    year = "2022"
}

@article{Navarro:1995iw,
    author = "Navarro, Julio F. and Frenk, Carlos S. and White, Simon D. M.",
    title = "{The Structure of cold dark matter halos}",
    eprint = "astro-ph/9508025",
    archivePrefix = "arXiv",
    doi = "10.1086/177173",
    journal = "Astrophys. J.",
    volume = "462",
    pages = "563--575",
    year = "1996"
}

@article{Schaye:2023jqv,
    author = "Schaye, Joop and others",
    title = "{The FLAMINGO project: cosmological hydrodynamical simulations for large-scale structure and galaxy cluster surveys}",
    eprint = "2306.04024",
    archivePrefix = "arXiv",
    primaryClass = "astro-ph.CO",
    doi = "10.1093/mnras/stad2419",
    journal = "Mon. Not. Roy. Astron. Soc.",
    volume = "526",
    number = "4",
    pages = "4978--5020",
    year = "2023"
}

@article{Kugel:2023wte,
    author = "Kugel, Roi and others",
    title = "{FLAMINGO: calibrating large cosmological hydrodynamical simulations with machine learning}",
    eprint = "2306.05492",
    archivePrefix = "arXiv",
    primaryClass = "astro-ph.CO",
    doi = "10.1093/mnras/stad2540",
    journal = "Mon. Not. Roy. Astron. Soc.",
    volume = "526",
    number = "4",
    pages = "6103--6127",
    year = "2023"
}

@article{Springel:2017tpz,
    author = "Springel, Volker and others",
    title = "{First results from the IllustrisTNG simulations: matter and galaxy clustering}",
    eprint = "1707.03397",
    archivePrefix = "arXiv",
    primaryClass = "astro-ph.GA",
    doi = "10.1093/mnras/stx3304",
    journal = "Mon. Not. Roy. Astron. Soc.",
    volume = "475",
    number = "1",
    pages = "676--698",
    year = "2018"
}

@article{Baltz:2007vq,
    author = "Baltz, Edward A. and Marshall, Phil and Oguri, Masamune",
    title = "{Analytic models of plausible gravitational lens potentials}",
    eprint = "0705.0682",
    archivePrefix = "arXiv",
    primaryClass = "astro-ph",
    reportNumber = "SLAC-PUB-12497",
    doi = "10.1088/1475-7516/2009/01/015",
    journal = "\jcap",
    volume = "01",
    pages = "015",
    year = "2009"
}

@article{Schneider:2015wta,
    author = "Schneider, Aurel and Teyssier, Romain",
    title = "{A new method to quantify the effects of baryons on the matter power spectrum}",
    eprint = "1510.06034",
    archivePrefix = "arXiv",
    primaryClass = "astro-ph.CO",
    doi = "10.1088/1475-7516/2015/12/049",
    journal = "\jcap",
    volume = "12",
    pages = "049",
    year = "2015"
}

@article{Oguri:2011vj,
    author = "Oguri, Masamune and Hamana, Takashi",
    title = "{Detailed cluster lensing profiles at large radii and the impact on cluster weak lensing studies}",
    eprint = "1101.0650",
    archivePrefix = "arXiv",
    primaryClass = "astro-ph.CO",
    doi = "10.1111/j.1365-2966.2011.18481.x",
    journal = "Mon. Not. Roy. Astron. Soc.",
    volume = "414",
    pages = "1851--1861",
    year = "2011"
}

@article{Schneider:2018pfw,
    author = "Schneider, Aurel and Teyssier, Romain and Stadel, Joachim and Chisari, Nora Elisa and Le Brun, Amandine M. C. and Amara, Adam and Refregier, Alexandre",
    title = "{Quantifying baryon effects on the matter power spectrum and the weak lensing shear correlation}",
    eprint = "1810.08629",
    archivePrefix = "arXiv",
    primaryClass = "astro-ph.CO",
    doi = "10.1088/1475-7516/2019/03/020",
    journal = "\jcap",
    volume = "03",
    pages = "020",
    year = "2019"
}

@article{Behroozi:2012iw,
    author = "Behroozi, Peter S. and Wechsler, Risa H. and Conroy, Charlie",
    title = "{The Average Star Formation Histories of Galaxies in Dark Matter Halos from $z=$0-8}",
    eprint = "1207.6105",
    archivePrefix = "arXiv",
    primaryClass = "astro-ph.CO",
    doi = "10.1088/0004-637X/770/1/57",
    journal = "Astrophys. J.",
    volume = "770",
    pages = "57",
    year = "2013"
}

@article{Hadzhiyska:2024qsl,
    author = "Hadzhiyska, B. and others",
    title = "{Evidence for large baryonic feedback at low and intermediate redshifts from kinematic Sunyaev-Zel{\textquoteright}dovich observations with ACT and DESI photometric galaxies}",
    eprint = "2407.07152",
    archivePrefix = "arXiv",
    primaryClass = "astro-ph.CO",
    reportNumber = "FERMILAB-PUB-24-0383-PPD",
    doi = "10.1103/kclp-x5j1",
    journal = "Phys. Rev. D",
    volume = "112",
    number = "8",
    pages = "083509",
    year = "2025"
}

@article{RiedGuachalla:2025byu,
    author = "Ried Guachalla, Bernardita and others",
    title = "{Backlighting extended gas halos around luminous red galaxies: Kinematic Sunyaev-Zel{\textquoteright}dovich effect from DESI Y1 and ACT data}",
    eprint = "2503.19870",
    archivePrefix = "arXiv",
    primaryClass = "astro-ph.GA",
    reportNumber = "FERMILAB-PUB-25-0196-PPD",
    doi = "10.1103/lqbj-wcqj",
    journal = "Phys. Rev. D",
    volume = "112",
    number = "10",
    pages = "103512",
    year = "2025"
}

@article{Salcido:2023etz,
    author = "Salcido, Jaime and McCarthy, Ian G. and Kwan, Juliana and Upadhye, Amol and Font, Andreea S.",
    title = "{SP(k) {\textendash} a hydrodynamical simulation-based model for the impact of baryon physics on the non-linear matter power spectrum}",
    eprint = "2305.09710",
    archivePrefix = "arXiv",
    primaryClass = "astro-ph.CO",
    doi = "10.1093/mnras/stad1474",
    journal = "Mon. Not. Roy. Astron. Soc.",
    volume = "523",
    number = "2",
    pages = "2247--2262",
    year = "2023"
}

@article{Behroozi:2019kql,
    author = "Behroozi, Peter and Wechsler, Risa H. and Hearin, Andrew P. and Conroy, Charlie",
    title = "{UniverseMachine: The correlation between galaxy growth and dark matter halo assembly from z = 0{\ensuremath{-}}10}",
    eprint = "1806.07893",
    archivePrefix = "arXiv",
    doi = "10.1093/mnras/stz1182",
    journal = "Mon. Not. Roy. Astron. Soc.",
    volume = "488",
    number = "3",
    pages = "3143--3194",
    year = "2019"
}

@ARTICLE{2025A&A...703L...3B,
       author = {{Broxterman}, Jeger C. and {Simon}, Patrick and {Porth}, Lucas and {Kuijken}, Konrad and {Wright}, Angus H. and {Asgari}, Marika and {Bilicki}, Maciej and {Heymans}, Catherine and {Hildebrandt}, Hendrik and {Hoekstra}, Henk and et al.},
        title = "{Matter power spectrum reconstruction with KiDS-Legacy: Improved internal {\ensuremath{\Lambda}}CDM consistency and preference for strong baryonic feedback}",
      journal = {\aap},
         year = 2025,
        month = oct,
       volume = {703},
          eid = {L3},
        pages = {L3},
          doi = {10.1051/0004-6361/202557182},
archivePrefix = {arXiv},
       eprint = {2509.08365},
 primaryClass = {astro-ph.CO},
       adsurl = {https://scixplorer.org/abs/2025A&A...703L...3B}
}

@ARTICLE{2021A&A...646A.140H,
       author = {{Heymans}, Catherine and {Tr{\"o}ster}, Tilman and {Asgari}, Marika and {Blake}, Chris and {Hildebrandt}, Hendrik and {Joachimi}, Benjamin and {Kuijken}, Konrad and {Lin}, Chieh-An and {S{\'a}nchez}, Ariel G. and {van den Busch}, Jan Luca and et al.},
        title = "{KiDS-1000 Cosmology: Multi-probe weak gravitational lensing and spectroscopic galaxy clustering constraints}",
      journal = {\aap},
         year = 2021,
        month = feb,
       volume = {646},
          eid = {A140},
        pages = {A140},
          doi = {10.1051/0004-6361/202039063},
archivePrefix = {arXiv},
       eprint = {2007.15632},
 primaryClass = {astro-ph.CO},
       adsurl = {https://scixplorer.org/abs/2021A&A...646A.140H}
}

@article{Mead:2015yca,
    author = "Mead, Alexander and Peacock, John and Heymans, Catherine and Joudaki, Shahab and Heavens, Alan",
    title = "{An accurate halo model for fitting non-linear cosmological power spectra and baryonic feedback models}",
    eprint = "1505.07833",
    archivePrefix = "arXiv",
    primaryClass = "astro-ph.CO",
    doi = "10.1093/mnras/stv2036",
    journal = "Mon. Not. Roy. Astron. Soc.",
    volume = "454",
    number = "2",
    pages = "1958--1975",
    year = "2015"
}

@article{Planck:2015koh,
    author = "Ade, P. A. R. and others",
    collaboration = "Planck",
    title = "{Planck 2015 results. XXVII. The Second Planck Catalogue of Sunyaev-Zeldovich Sources}",
    eprint = "1502.01598",
    archivePrefix = "arXiv",
    primaryClass = "astro-ph.CO",
    doi = "10.1051/0004-6361/201525823",
    journal = "Astron. Astrophys.",
    volume = "594",
    pages = "A27",
    year = "2016"
}

@article{Euclid:2024yrr,
       author = {{Euclid Collaboration} and {Mellier}, Y. and {Abdurro'uf} and {Acevedo Barroso}, J.~A. and {Ach{\'u}carro}, A. and {Adamek}, J. and {Adam}, R. and {Addison}, G.~E. and {Aghanim}, N. and {Aguena}, M. and {Ajani}, V. and {Akrami}, Y. and {Al-Bahlawan}, A. and {Alavi}, A. and {Albuquerque}, I.~S. and {Alestas}, G. and {Alguero}, G. and {Allaoui}, A. and {Allen}, S.~W. and {Allevato}, V. and {Alonso-Tetilla}, A.~V. and {Altieri}, B. and {Alvarez-Candal}, A. and {Alvi}, S. and {Amara}, A. and {Amendola}, L. and {Amiaux}, J. and {Andika}, I.~T. and {Andreon}, S. and {Andrews}, A. and {Angora}, G. and {Angulo}, R.~E. and {Annibali}, F. and {Anselmi}, A. and {Anselmi}, S. and {Arcari}, S. and {Archidiacono}, M. and {Aric{\`o}}, G. and {Arnaud}, M. and {Arnouts}, S. and {Asgari}, M. and {Asorey}, J. and {Atayde}, L. and {Atek}, H. and {Atrio-Barandela}, F. and {Aubert}, M. and {Aubourg}, E. and {Auphan}, T. and {Auricchio}, N. and {Aussel}, B. and {Aussel}, H. and {Avelino}, P.~P. and {Avgoustidis}, A. and {Avila}, S. and {Awan}, S. and {Azzollini}, R. and {Baccigalupi}, C. and {Bachelet}, E. and {Bacon}, D. and {Baes}, M. and {Bagley}, M.~B. and {Bahr-Kalus}, B. and {Balaguera-Antolinez}, A. and {Balbinot}, E. and {Balcells}, M. and {Baldi}, M. and {Baldry}, I. and {Balestra}, A. and {Ballardini}, M. and {Ballester}, O. and {Balogh}, M. and {Ba{\~n}ados}, E. and {Barbier}, R. and {Bardelli}, S. and {Baron}, M. and {Barreiro}, T. and {Barrena}, R. and {Barriere}, J. -C. and {Barros}, B.~J. and {Barthelemy}, A. and {Bartolo}, N. and {Basset}, A. and {Battaglia}, P. and {Battisti}, A.~J. and {Baugh}, C.~M. and {Baumont}, L. and {Bazzanini}, L. and {Beaulieu}, J. -P. and {Beckmann}, V. and {Belikov}, A.~N. and {Bel}, J. and {Bellagamba}, F. and {Bella}, M. and {Bellini}, E. and {Benabed}, K. and {Bender}, R. and {Benevento}, G. and {Bennett}, C.~L. and {Benson}, K. and {Bergamini}, P. and {Bermejo-Climent}, J.~R. and {Bernardeau}, F. and {Bertacca}, D. and {Berthe}, M. and {Berthier}, J. and {Bethermin}, M. and {Beutler}, F. and {Bevillon}, C. and {Bhargava}, S. and {Bhatawdekar}, R. and {Bianchi}, D. and {Bisigello}, L. and {Biviano}, A. and {Blake}, R.~P. and {Blanchard}, A. and {Blazek}, J. and {Blot}, L. and {Bosco}, A. and {Bodendorf}, C. and {Boenke}, T. and {B{\"o}hringer}, H. and {Boldrini}, P. and {Bolzonella}, M. and {Bonchi}, A. and {Bonici}, M. and {Bonino}, D. and {Bonino}, L. and {Bonvin}, C. and {Bon}, W. and {Booth}, J.~T. and {Borgani}, S. and {Borlaff}, A.~S. and {Borsato}, E. and {Bose}, B. and {Botticella}, M.~T. and {Boucaud}, A. and {Bouche}, F. and {Boucher}, J.~S. and {Boutigny}, D. and {Bouvard}, T. and {Bouwens}, R. and {Bouy}, H. and {Bowler}, R.~A.~A. and {Bozza}, V. and {Bozzo}, E. and {Branchini}, E. and {Brando}, G. and {Brau-Nogue}, S. and {Brekke}, P. and {Bremer}, M.~N. and {Brescia}, M. and {Breton}, M. -A. and {Brinchmann}, J. and {Brinckmann}, T. and {Brockley-Blatt}, C. and {Brodwin}, M. and {Brouard}, L. and {Brown}, M.~L. and {Bruton}, S. and {Bucko}, J. and {Buddelmeijer}, H. and {Buenadicha}, G. and {Buitrago}, F. and {Burger}, P. and {Burigana}, C. and {Busillo}, V. and {Busonero}, D. and {Cabanac}, R. and {Cabayol-Garcia}, L. and {Cagliari}, M.~S. and {Caillat}, A. and {Caillat}, L. and {Calabrese}, M. and {Calabro}, A. and {Calderone}, G. and {Calura}, F. and {Camacho Quevedo}, B. and {Camera}, S. and {Campos}, L. and {Ca{\~n}as-Herrera}, G. and {Candini}, G.~P. and {Cantiello}, M. and {Capobianco}, V. and {Cappellaro}, E. and {Cappelluti}, N. and {Cappi}, A. and {Caputi}, K.~I. and {Cara}, C. and {Carbone}, C. and {Cardone}, V.~F. and {Carella}, E. and {Carlberg}, R.~G. and {Carle}, M. and {Carminati}, L. and {Caro}, F. and {Carrasco}, J.~M. and {Carretero}, J. and {Carrilho}, P. and {Carron Duque}, J. and {Carry}, B.},
        title = "{Euclid: I. Overview of the Euclid mission}",
      journal = {\aap},
         year = 2025,
        month = may,
       volume = {697},
          eid = {A1},
        pages = {A1},
          doi = {10.1051/0004-6361/202450810},
archivePrefix = {arXiv},
       eprint = {2405.13491},
 primaryClass = {astro-ph.CO},
       adsurl = {https://ui.adsabs.harvard.edu/abs/2025A&A...697A...1E}
}

@article{Arico:2020lhq,
    author = "Aric{\`o}, Giovanni and Angulo, Raul E. and Contreras, Sergio and Ondaro-Mallea, Lurdes and Pellejero-Iba{\~n}ez, Marcos and Zennaro, Matteo",
    title = "{The BACCO simulation project: a baryonification emulator with neural networks}",
    eprint = "2011.15018",
    archivePrefix = "arXiv",
    primaryClass = "astro-ph.CO",
    doi = "10.1093/mnras/stab1911",
    journal = "Mon. Not. Roy. Astron. Soc.",
    volume = "506",
    number = "3",
    pages = "4070--4082",
    year = "2021"
}

@article{Paviot:2026rkq,
    author = "Paviot, R. and others",
    title = "{UNIONS: Red and blue alignments of DESI DR1 galaxies}",
    eprint = "2610.40411",
    archivePrefix = "arXiv",
    primaryClass = "astro-ph.CO",
    month = "10",
    year = "2026"
}

@article{Lange:2023ydq,
    author = "Lange, Johannes U.",
    title = "{nautilus: boosting Bayesian importance nested sampling with deep learning}",
    eprint = "2306.16923",
    archivePrefix = "arXiv",
    primaryClass = "astro-ph.IM",
    doi = "10.1093/mnras/stad2441",
    journal = "Mon. Not. Roy. Astron. Soc.",
    volume = "525",
    number = "2",
    pages = "3181--3194",
    year = "2023"
}

@article{McCarthy:2024tvp,
    author = "McCarthy, Ian G. and others",
    title = "{FLAMINGO: combining kinetic SZ effect and galaxy{\textendash}galaxy lensing measurements to gauge the impact of feedback on large-scale structure}",
    eprint = "2410.19905",
    archivePrefix = "arXiv",
    primaryClass = "astro-ph.CO",
    doi = "10.1093/mnras/staf731",
    journal = "Mon. Not. Roy. Astron. Soc.",
    volume = "540",
    number = "1",
    pages = "143--163",
    year = "2025"
}

@article{AtacamaCosmologyTelescope:2020wtv,
    author = "Schaan, Emmanuel and others",
    collaboration = "Atacama Cosmology Telescope",
    title = "{Atacama Cosmology Telescope: Combined kinematic and thermal Sunyaev-Zel\textquoteright{}dovich measurements from BOSS CMASS and LOWZ halos}",
    eprint = "2009.05557",
    archivePrefix = "arXiv",
    primaryClass = "astro-ph.CO",
    doi = "10.1103/PhysRevD.103.063513",
    journal = "Phys. Rev. D",
    volume = "103",
    number = "6",
    pages = "063513",
    year = "2021"
}

@article{LSST:2008ijt,
    author = "Ivezi\'c, \v{Z}eljko and others",
    collaboration = "LSST",
    title = "{LSST: from Science Drivers to Reference Design and Anticipated Data Products}",
    eprint = "0805.2366",
    archivePrefix = "arXiv",
    primaryClass = "astro-ph",
    reportNumber = "SLAC-PUB-16076",
    doi = "10.3847/1538-4357/ab042c",
    journal = "Astrophys. J.",
    volume = "873",
    number = "2",
    pages = "111",
    year = "2019"
}

@article{Sheth:1999mn,
    author = "Sheth, Ravi K. and Tormen, Giuseppe",
    title = "{Large scale bias and the peak background split}",
    eprint = "astro-ph/9901122",
    archivePrefix = "arXiv",
    doi = "10.1046/j.1365-8711.1999.02692.x",
    journal = "Mon. Not. Roy. Astron. Soc.",
    volume = "308",
    pages = "119",
    year = "1999"
}

@article{giri2021emulation,
       author = {{Giri}, Sambit K. and {Schneider}, Aurel},
        title = "{Emulation of baryonic effects on the matter power spectrum and constraints from galaxy cluster data}",
      journal = {\jcap},
         year = 2021,
        month = dec,
       volume = {2021},
       number = {12},
          eid = {046},
        pages = {046},
          doi = {10.1088/1475-7516/2021/12/046},
archivePrefix = {arXiv},
       eprint = {2108.08863},
 primaryClass = {astro-ph.CO},
       adsurl = {https://ui.adsabs.harvard.edu/abs/2021JCAP...12..046G}
}

\end{document}